%% file: main.tex
\documentclass{article}[11pt] 

\usepackage[
backend=biber,
style=alphabetic,
]{biblatex}
\title{Bib}
\newcommand\citet[1]{%
    \citeauthor{#1}~(\citeyear{#1})%
}

\usepackage[margin=3cm]{geometry}

\newtoggle{draft}

\newtoggle{nips}
\togglefalse{nips}

\newtoggle{aistats}
\togglefalse{aistats}

\let\regularcite\cite 
\renewcommand\cite[1]{
    \iftoggle{nips}{\parencite{#1}}{\regularcite{#1}} 
}

\makeatletter
 
\usepackage{imports}

\counterwithout{theorem}{section}

\DTMlangsetup[en-GB]{ord=raise,monthyearsep={,\space}}
\DTMsavedate{date}{2021-07-21}

\begin{document}

\mathtoolsset{showonlyrefs=false}  

\iftoggle{aistats}{
    \twocolumn[
    \aistatstitle{
    Fixed-Cost Incentives for Competency Measurable Subset Optimisation: Complexity and Online Learning
    }
    \aistatsauthor{ Author 1 \And Author 2 \And  Author 3 }
    \aistatsaddress{ Institution 1 \And  Institution 2 \And Institution 3 } ]
    }{  
    \title{
    Optimal Contract Design for Rank Ordered Gain Functions with Modular Costs}
    \date{} 
    \author{
        Riebaki AI\footnote{Corresponding author: Larkin W. Liu. \texttt{larkin@riebaki.com}} 
    } 
    \maketitle
    \vspace{-0.8cm} 
}

\begin{abstract}
    We study the problem of optimal incentive learning and design in a multi-agent setting, where a principal must incentivize a group of agents to collectively form a classification decision with measurable utility. Each subset of agents is associated with a collective competency, captured by an aggregation function computable from the individual competencies of the agents in that subset.  We employ a linear contract appropriate for crowdsourcing, with a structure that allows incentivisation to take place on a fixed-cost basis. Motivated by widely used aggregation rules, we introduce a new class of aggregation functions, called augmented rank-ordered gain functions (ARGFs), which captures a broad family of practically relevant schemes, establishing the relations between ARGFs and classical set function classes, including submodular and subadditive functions. 
    
    Although, the optimal subset, defined as a subset maximizing the net utility minus the total additive cost, is NP-hard, we provide results revealing a sharp complexity transition governed by a Lipschitz parameter of the aggregation function: depending on its value, the problem ranges from being in $\mathsf{P}$ to being harder than $\mathsf{APX}$. We provide exact polynomial-time algorithms for the tractable regimes and develop approximation algorithms for the NP-hard regimes. For the setting of repeated interaction under imperfect information, we propose a no-regret learning algorithm for each setting that allows the principal to asymptotically converge to the optimal contract design under any explicit constant-factor approximation.
\end{abstract}

\clearpage
\tableofcontents
\clearpage

\clearpage

\input{sections/introduction}

\input{sections/body}

\input{sections/learning}

\input{sections/conclusion}
\input{sections/appendix}

\paragraph{AI Disclosure Statement:} The multi-agent actor-critic system of Riebaki AI's proprietary research agent pilot, consisting of state of the art foundation models operating in tandem with reinforcement learning paradigms, was utilised to assist with authoring this paper. Specifically, AI helped generate novel ideas and counterarguments; clean up typos and rephrase sentences; generate proofs for possible theorems under human guidance at scale, with all proofs and logical arguments verified by human inspection and unverified arguments discarded. The AI research agent provided technical reviews and assessed the article, both by human and critic agents. These tools materially affected the development of ideas, exposition, and theory exploration. A special thanks to collaborators at the Technical University of Munich for providing essential human feedback. The human author(s) verified the correctness and originality of all content, and take full responsibility for the accuracy, originality, and integrity of the submission. 

\printbibliography

\iftoggle{draft}{
\clearpage
\input{sections/additional_draft_notes}
\clearpage
\input{sections/empirical}
\clearpage
\input{sections/scrap}
}

\end{document}

%% file: sections/introduction.tex
\section{Introduction}
Set functions serve as fundamental objects in combinatorial optimisation, algorithmic game theory, and mechanism design. Formally, a set function $f: 2^{\mathcal{E}} \to \mathbb{R}$ maps every subset of a ground set $\mathcal{E}$ to a real value. Such functions naturally model coverage, diversity, diminishing returns, and synergy effects across a wide range of applications, including sensor placement, influence maximization in social networks, document summarization, facility location, and resource allocation in computational systems\cite{krause:2014_submodular,krause:2009_sensor,kempe:2003_influence}. Previous work has extensively studied optimisation problems involving important classes of set functions, such as submodular and subadditive functions. These optimisation problems are often NP-hard, making the design of approximation algorithms particularly important. For instance, submodular functions, which satisfy the diminishing marginal returns property, admit strong algorithmic guarantees such as the greedy algorithm's $(1-1/e)$-approximation for monotone maximization under cardinality constraints \cite{nemhauser:1978_1_1e_submodular} and a tight $1/2$-approximation for unconstrained non-monotone submodular maximization \cite{buchbinder2015tight}. Subadditive functions form a strictly broader class than submodular functions and are therefore, in general, computationally more challenging to optimise over.

Subadditivity is a natural and robust modelling assumption for many real-world multi-agent systems, with applications in welfare maximization, prophet inequalities, and cost-sharing mechanisms. From a computational standpoint, optimising (or approximating) objectives under subadditive valuations is frequently NP-hard and resistant to strong approximation guarantees---often harder than APX-hard \cite{khanna:1998_NP_hardness_syntactic, crescenzi:1991_NP_completeness}. Inapproximability results typically arise via reductions from label cover or other partitioning problems, even when value or demand oracles are provided. This motivates the study of realistic structural restrictions and auxiliary information that restore tractability while preserving modelling fidelity. A relevant refinement of the generic subadditive set function for capturing collaborative performance in heterogeneous multi-agent systems is the incorporation of \emph{agent competency} as side information. While the overall value of a set of participating agents remains subadditive, each agent is associated with an individual competency parameter---representing attributes such as skill level, data quality, or model specialization---that reflects its contribution to the collective outcome. This assumption is well-justified in heterogeneous environments such as crowdsourcing platforms, federated learning systems, and large language model (LLM) routing, where agents are inherently non-identical and their contributions depend on their capabilities \cite{whitehill:2009_crowdsource_labels, zhang:2016_sensor_mobile, goel:2025_optimal_grading_contest}.

Beyond collective competency, practical systems must also account for the cost of engaging agents. In many applications, selecting an agent incurs a participation cost independent of its marginal contribution, such as worker acquisition and opportunity costs in gig economies, API usage costs in LLM serving, or activation costs in edge computing systems. Incorporating such costs leads to a richer combinatorial problem that captures the trade-off between collective performance and resource expenditure. In this paper, we focus on an additive cost model in which the total cost of a committee is obtained by linearly aggregating the individual costs of its selected agents. Motivated by these settings, we introduce the class of \textit{augmented rank-ordered gain functions} (ARGFs), a subclass of subadditive functions that incorporates agents' competency information. ARGFs are endowed with the natural monotonicity property that replacing an agent in a committee with another agent of higher competency cannot decrease the overall collective value of the committee. This property captures the intuition that more capable agents should not degrade a team's performance, while still allowing for complex interactions among agents. We show that this property is sufficiently powerful to make optimisation problems with objectives in the ARGF class tractable.

The principal's objective is to form an optimal committee by maximizing its \textit{net utility}, defined as the collective value of the selected committee, represented by an ARGF, minus its total additive cost. In the first part of the paper, we study this problem in the \textit{perfect information} setting, where the principal has complete knowledge of agents' competencies and costs. We show that, although the additional property of the ARGF class can make the optimisation problem tractable, incorporating even additive costs can render the resulting net-utility maximization problem intractable. More precisely, we characterize the computational complexity of the net-utility problem and show that its hardness exhibits a sharp transition: depending on a Lipschitz parameter of the ARGF class, the problem ranges from being harder than APX to being polynomial-time solvable. For the computationally hard regimes, we develop approximation algorithms with approximation guarantees under mild structural assumptions on agents' parameters, while for the tractable regimes, we provide exact algorithms. In our analysis, we identified a critical boundary in the complexity transition. At this boundary, we show that the problem is, in general, weakly NP-hard; however, the existence of a constant-factor approximation algorithm remains an open problem.

In modern networked economies---including ride-sharing platforms, edge computing systems, LLM serving, and federated learning---a principal must design incentive mechanisms that align the self-interested behavior of independent agents with global system objectives \cite{bandiera2022incentive,liu:2022_contract_fl}. High-powered, performance-based incentives have been shown to effectively improve measurable outcomes, such as driver supply and computational throughput \cite{castiglioni2023multi}. However, effective incentive design typically requires knowledge of agents' underlying parameters, which may not be available a priori. To address this limitation, we introduce an online interaction model in the second part of the paper between a principal and a population of agents over a time horizon $T$. At each round, the principal forms a committee by incentivizing agents to participate. Through repeated interactions, the principal gradually learns the unknown agent parameters while incurring regret (see Def.~\ref{def:regret}), which measures the performance loss compared with the optimal committee that could be selected with full knowledge of the parameters. We develop bandit-style algorithms that enable the principal to sequentially form committees by balancing exploration for parameter learning and exploitation for utility maximization, achieving a no-regret outcome.

\subsection{Related Work}

\textbf{Combinatorial optimisation with Costs.}
Our offline problem relates to classical work in combinatorial optimisation.
A first line of related work studies the maximization of a value (set) function $f: 2^{\mathcal{E}} \rightarrow \mathbb{R}_{\geq 0}$  given an explicit cost function $c: 2^\mathcal{E} \rightarrow \mathbb{R}_{\geq 0}$, typically as a profit maximization objective of the form $f(S) - c(S)$. This has been studied for unconstrained submodular maximization with modular costs, where $f$ is non-negative and monotone \cite{UnconstrainedSubModularMaxModularCosts}. When the problem includes additional constraints, such as a knapsack or matroid constraint, continuous greedy and related techniques~\cite{sviridenko2004submodular, calinescu2011maximizing} achieve near-optimal \((1-1/e)\)-approximations for monotone submodular objectives.

Maximization of a set function penalized by additive costs arises frequently in combinatorial optimisation, economics, and machine learning. Subtracting a modular cost term preserves submodularity but typically produces a non-monotone objective, even if \(f\) is monotone. Classical work of \cite{Feige:2007_nonmonotone_submod} give the first constant-factor approximation algorithms for a non-negative, non-monotone submodular functions. For this unconstrained net-utility problem, the \textit{double greedy algorithm} by \citeauthor{buchbinder2015tight} \cite{buchbinder2015tight} provide a tight \(1/2\)-approximation, while simple greedy heuristics generally lack guarantees.

A broader but less structured class considers subadditive or fractionally subadditive objectives. \cite{feige2010subadditive} gives a 2-approximation algorithm for welfare maximization with subadditive utility functions under oracle access. In contrast, we consider a net-utility maximization problem of the form $f(S)-\sum_{i\in S}c_i$, where $f$ belongs to a subclass of subadditive functions. (See \textnormal{ARGFs} in Sec. \ref{sec:argf_description}.) We show that, despite the polynomial-time tractability of unconstrained maximization of $f$, incorporating expert costs can fundamentally increase the computational complexity, making the resulting net-utility maximization problem harder than APX. (See Thm. \ref{thm:uMaxNPHardAPX}.)

\textbf{Algorithmic Contract Design.}
Another related line of work is algorithmic contract design \cite{dutting:2019_simple_vs_optimal_contracts,dutting:2021_complexity_of_contracts}, for example, combinatorial contracts \cite{dutting:2022_combinatorial_contracts} and multi-agent contracts \cite{dutting:2023_multi_agent_contract}, where in the latter a principal incentivizes a team of agents to take costly actions to maximize her utility. Contract design typically studies the hidden-action case; in this sense, the principal observes only the outcomes, not the agent's actions. However, a shortcoming is that the principal has no recourse for confirming whether an agent actually participated in the profit-sharing scheme, leading to moral hazard in which certain agents are incentivized to act as freeloaders. In our work, we reasonably assume that the principal has knowledge of the agent's participation.


\textbf{Online Learning.} Thee online learning setting is connected to the classical no-regret learning literature in bandits \cite{lattimore:2020_bandit_book}, and in particular combinatorial multi-armed bandits (CMAB) \cite{pmlr-v28-chen13a}, which typically assume access to an offline approximation oracle for solving the underlying combinatorial optimisation problem.
There is a wide range of work in bandit feedback settings like semi-bandits \cite{pmlr-v132-jourdan21a,neu2016importance}, with sampling budget \cite{NEURIPS2022_820e9599}, with knapsack constraints \cite{sankararaman18a_CBwK_IID}. There is a close line of work that builds on designing learning algorithms for combinatorial problems (e.g. submodular functions), based on robust offline approximation algorithms.
In particular, \cite{niazadeh:2021_online_greedy} gives a reduction from offline greedy to online algorithm, while \cite{nie2023framework} showcases a general offline algorithm to online algorithm, where the guarantee depends on robustness parameters of the $\alpha$-approximation offline algorithm. Nevertheless this avenue of reasoning relies on the construction of a black-box algorithm that can optimise the value oracle (which in our problem is not something available - See \ref{thm:uMaxNPHardAPX}). We model the dynamic interaction between a principal and a cohort of agents as a single-leader, multi-follower Stackelberg game, a common framework for principal-agent problems. Tasks arrive sequentially over time (e.g., user queries to an LLM ensemble or jobs in an edge computing network). For each task, the principal (leader) first proposes a contract---a payment vector or commission scheme. Each agent (follower) then independently decides whether to participate based on its private costs, competencies, and the offered incentives. The principal's goal is to optimise a long-term system-wide objective, such as aggregate output quality or cost-efficiency, captured by a subadditive set function over participating agents, modulated by competencies and subject to fixed modular cost of participation. Provided the approximation algorithms in Sec. \ref{sec:ApproximationAlgorithms}, and drawing from the valuation learning work of \cite{kleinberg:2003_demand_learning} for our algorithmic contract design problem, we provide learning algorithms that guarantee an $\alpha$-regret on the order of $\bigO(\log T)$.




%% file: sections/body.tex
\section{Preliminaries}

\subsection{Model Specifics}

We model the system as a repeated turn-based single-leader multi-follower Stackelberg game with $N$ agents. The principal takes an action $\aB$, which is a vector in $\mathbb{R}^{2N}$, where w.l.o.g. $\aB \in (x_n, y_n) \in [0,1] \times \mathbb{R}_+, n \in \setB\deF\{1,...,N\}$, determining the incentive levels for each agent. From \cite{dutting:2023_multi_agent_contract, gong:2024_principal_contracts}, consider a scenario where for $N$ agents, each agent can choose to participate in a task or not, denoted as, $b \in \{0, 1\}$, and their joint action space is $\bB \in \{0, 1 \}^N$. In the multi-agent setting, the agents can only choose to participate (and make a contribution) or opt out. The follower's participation is defined by vector $\bB \in \{0, 1 \}^N$, here $\bB$ is the set of all participating agents \footnote{Notwithstanding a bit of notation abuse, $\bB$ can also represent a vector where $1$ at index $b$ means that the agent participated in the group effort, and $0$ otherwise}. Furthermore, each agent is subject to a cost of participation in the joint effort $c_i$, where this cost is additively subtracted from the reward gained from participation (which depends on the group effort). 

\paragraph{Value Oracle $f$:} Let $f$ be defined as a function $f: 2^{\setB} \to \mathbb{R}$ as a set function which takes a subset of participating agents, $\bB$, and returns a payment based on the realised outcome due to the joint agent action.  $2^{\setB}$ denotes the power set of $\setB$.  This outcome $f(\bB)$ denotes a probability of success, $\text{Im}(f) \in [0, 1]$. In a resource division scenario, this aggregate outcome is divided, fairly or otherwise, among all agents given some criteria. moving forward we will also refer to this $f(\bB)$ as an \textit{value oracle} , denoting outcomes of agent participation (i.e. group effort, predictive elections etc.) \cite{dutting:2023_multi_agent_contract}.

\paragraph{Net Utility Function $\netUtilFunc$:} Given a value oracle $f$ and additive costs $c_i \geq 0, \,\, \forall b \in \bB$ let the net utility function be represented as the by a net utility function $\mu$ with corresponding utility oracle $\bOPT$, denoted as,

\vspace{12pt}

\noindent
\begin{minipage}[t]{0.48\textwidth}
\begin{equation}
  \netUtilFunc(\bB)
  =
  f(\bB) - \sum_{i \in \bB} c_i,
  \label{eq:netUtilFunc}
\end{equation}
\end{minipage}
\hfill
\begin{minipage}[t]{0.48\textwidth}
\begin{equation}
  \bOPT
  =
  \argmax_{\bB \in \powSetB} \netUtilFunc(\bB).
  \label{eq:opt}
\end{equation}
\end{minipage}

\vspace{12pt}





Where \( c_i: i \to \mathbb{R}^+ \) assigns an additive cost to each element, and $\powSetB\subseteq \{0,1\}^N$ is the set of all possible combinatorial participations. Essentially, $\bOPT$ is the solution to the net utility function $\netUtilFunc$ under a given set of fixed costs $c_i, \forall b \in \bB$ and any set function $f(\bB)$. A key application of this set up can be found in the area of fixed-fee crowdsourcing, where a fixed cost is supplied to each agent, and they decide independently on whether or not to accept the contract. The intuition is that the principal will pay a fee that is as close to the break-even internal agent cost as possible. We refer to this as the $\mu$-\textsc{Maximisation} problem (\uMax). Note moving forward, we use $f(S)$ and $f(\{p_i,... p_j \})$ interchangeably, as we can use the competency of each agent to represent the agent (for convenience in notation).



\subsection{Augmented Rank-Ordered Gain Functions (ARGF)}

Consider a group of workers selected to perform a task on aggregate, where a worker’s competency $p_i$ positively contributes to the group’s aggregate competency, though as the group grows, any given worker’s marginal influence declines regardless of their competency—reflecting for example team composition in software projects or roster building generally \cite{mockus:2002_opensource_team}; a technical application appears in decentralized multi-sensor data fusion, where each sensor provides noisy observations of a latent state, the value oracle $f(\cdot)$ aggregates sensor inputs into a global measure of reduced uncertainty, and as the number of active sensors increases, the system exhibits diminishing marginal utility (which may degrade or improve with individual sensor accuracy), with asymptotic accuracy approaching a limit set by environmental noise and irreducible aleatoric uncertainty \cite{zhang:2016_sensor_mobile, tsitsiklis:1985_asymptotic_sensor}.

\paragraph{Model Applications:} The ARGF is a general asymptotic value oracle that captures how aggregate performance improves with the addition of competent agents while exhibiting diminishing returns, and it finds application across diverse domains such as team composition, sensor fusion, and expert panels. In team settings, a worker's positive contribution increases with their competency but decreases marginally as team size grows, regardless of individual skill \cite{mockus:2002_opensource_team}. In decentralized multi-sensor data fusion, sensors with varying precision provide noisy observations of a latent state, and the aggregation rule reduces uncertainty with diminishing marginal utility as more sensors are added, eventually approaching a limit set by environmental and aleatory noise \cite{zhang:2016_sensor_mobile, tsitsiklis:1985_asymptotic_sensor}. Similarly, in expert panels, the value oracle can represent accuracy functions where multiple weak predictors are aggregated, and the framework supports studying optimal incentive schemes for prediction markets \cite{liu:2025_omoe, everaere:2010_belief_merging_truth_tracking, tziralis:2007_prediction_markets}. Thus, the ARGF model provides a unifying lens for systems where collective intelligence improves with participation but faces inherent saturation limits. 

\subsection{Formal Properties of the ARGF} \label{sec:argf_description}

We formally define the class of ARGFs, which forms a subclass of bounded subadditive functions.

\begin{definition}[ARGF]\label{def:ARGF}
We say a real-valued set function $f:2^\E\to\mathbb R$ is an \emph{ARGF} when the following properties hold:
\begin{enumerate}[
    label=(\arabic*),
    itemsep=4pt,
    topsep=4pt,
    parsep=0pt,
    partopsep=0pt,
    leftmargin=*
]
    \item \label{prop:argf-anchoring}
    \textbf{Anchoring:} $f(\emptyset) = 0$.  

    \item \label{prop:argf-boundedness}
    \textbf{Boundedness:} $f$ is bounded between $[0,1]$.

    \item \label{prop:argf-oracle}
    \textbf{Oracle Property:} Given the set of competencies $\{p_i\}_{i \in \E}$, $f(S)$ is computable in polynomial time with respect to input size, i.e., there exists a constant $K_f$ such that the runtime is in $\bigO(|S|^{K_f})$.

    \item \label{prop:argf-subadditivity}
    \textbf{Sub-additivity:} For any two subsets $S_1, S_2\subseteq\E$,
    \[
        f(S_1\cup S_2) \le f(S_1) + f(S_2).
    \]

    \item \label{prop:argf-competency}
    \textbf{Competency Property:} For any $i,j\in\E$ and any subset $S\subseteq \E\setminus\{i,j\}$,
    \[
        p_i \geq p_j \implies f(S\cup\{i\}) \geq f(S\cup\{j\}).
    \]
\end{enumerate}
\end{definition}

\begin{figure}[h!]
    \centering
    \includegraphics[width=0.55\linewidth]{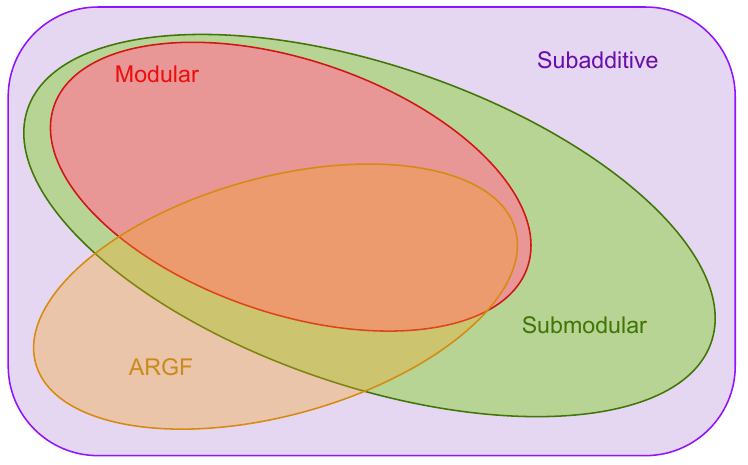}
    \caption{Unique classification of ARGF functions.}
    \label{fig:subadditive_classification}
\end{figure}

One of the key properties of the ARGF is the imposition of a measure of \textit{competency} (Prop. \ref{prop:argf-competency}) on top of a bounded and subadditive structure. Of course there exist overlap between submodular functions, and ARGF's, Fig. \ref{fig:subadditive_classification} provides an illustration of the function classification, which has ramifications on the computational complexity of such functions. 

We can infer from Prop. \ref{prop:argf-competency}, that the competency measure of any agent belonging to the optimal solution to $\aRGF(\cdot)$, will be greater that of any agent that does not belong. Therefore, this can simplify the solution to the optimisation problem by taking a maximum over all agents ranked by their competencies. We can thus solve the maximization problem for any ARGF via enumeration linear to the size of $|\setB|$, indicating that the maxmisation problem is not NP-hard. 


\section{Hardness \& Computation of the \uMax Problem}\label{sec.hardness}


\begin{theorem} \label{thm:uMaxNPHardAPX}
\textbf{NP-Hardness of \uMax:} The \textsc{$\mu$-Max} problem is NP-hard, specifically outside the APX class and is therefore hard to approximate within a factor of $|\setB|^{1-\delta}$ for any (fixed constant) $\delta > 0$, unless $P=NP$.
\end{theorem}

\begin{proof}

We demonstrate a reduction from \textsc{Maximum Independent Set}, which is known to be hard to approximate within a factor of $n^{1-\delta}$ for any (fixed constant) n$\delta > 0$ \cite{Hastad1996Clique,Zuckerman2007,DBLP:conf/approx/BravermanDSW24}. Consequently, the problem is not in APX. Let \(G=(V,E)\) be an undirected graph with \(n=|V|\). The ground set of agents is,

\[
\setB=V.
\]
We define a function \(h:2^V\to[0,1]\) by,
\[
h(S)
=
\begin{cases}
|S|/n, & \text{if } S \text{ is an independent set in }G,\\[4pt]
0, & \text{otherwise.}
\end{cases}
\]
Maximizing \(h\) is equivalent to finding a maximum independent set, since
\[
\max_{S\subseteq V} h(S)=\frac{\rho\bigO(G)}{n},
\]

where \(\rho\bigO(G)\) denotes the independence number of \(G\). The function \(h\) is polynomial-time computable, and also subadditive. Suppose if \(A\cup B\) is not independent, then,
\[
h(A\cup B)=0\le h(A)+h(B).
\]
However, if \(A\cup B\) is independent, then both \(A\) and \(B\) are also independent, hence,
\[
h(A\cup B)
=
\frac{|A\cup B|}{n}
\le
\frac{|A|}{n}+\frac{|B|}{n}
=
h(A)+h(B).
\]

Next, by defining a corresponding measure where,

\[
p_i=\frac{n-i+1}{2n^2} \implies p_1>p_2>\cdots>p_n,
\]

we can impose an arbitrary strict ordering on the vertices where,
$
1\succ 2\succ \cdots \succ n.
$ Subsequently, We consider the summation,

\begin{align} 
    f(S) = \sum_{i\in S}p_i+\varepsilon h(S). \label{eq:f_s_max_indep_set_reduc}
\end{align}

where, $\varepsilon=\frac{1}{4n^2}.$ \\

\noindent We verify that \(f\in\mathrm{ARGF}\) to demonstrate that is embodies the properties of the ARGF.

\sectiondivider

\begin{enumerate}[label=(\roman*), leftmargin=5pt, ]

    \item \textbf{Anchoring:} To satisfy Prop.~\ref{prop:argf-anchoring}, it is evident from Eq.~\eqref{eq:f_s_max_indep_set_reduc} that 
    \(f(\emptyset)=0\).
    
    \item \textbf{Boundedness:} 
    To satisfy Prop. \ref{prop:argf-boundedness}, we show that\(f\) is bounded. Indeed,
    \[
        \sum_{i=1}^n p_i
        =
        \sum_{i=1}^n \frac{n-i+1}{2n^2}
        =
        \frac{n(n+1)}{4n^2}
        =
        \frac{n+1}{4n}
        \le \frac{1}{2}
    \]
    for \(n\ge 1\), and
    \[
        \varepsilon h(S)\le \varepsilon\le \frac{1}{4}.
    \]
    Thus,
    \[
        f(S)\in[0,1]
    \]
    for every \(S\subseteq \setB\).

    \item \textbf{Oracle Property:} To satisfy Prop. \ref{prop:argf-oracle} \(f\) is polynomial-time computable because both the modular term and \(h\) are polynomial-time computable.

    \item \textbf{Subadditivity:} To satisfy Prop. \ref{prop:argf-subadditivity}, we see that \(f\) is subadditive, since for any \(A, B \subseteq N\),
    \[
        f(A \cup B) = \sum_{i\in A \cup B}p_i+\varepsilon h(A \cup B) 
        \leq \sum_{i\in A} p_i + \sum_{i\in B}p_i + \epsilon \cdot(h(A) + h(B)) = f(A) + f(B).
    \]

    \item \textbf{Competency Property:} 
    To verify the competency property, from Prop.~\ref{prop:argf-competency}, we set \(p_i=p_i\). Let \(i,j\in N\) satisfy \(p_i\ge p_j\). Since the \(p_i\)'s are strictly ordered, this means that \(i\) is ranked at least as high as \(j\). For every \(B\subseteq N\setminus\{i,j\}\),
    $
        f(B\cup\{i\})-f(B\cup\{j\})
        =
        (p_i - p_j)
        +
        \varepsilon\bigl(h(B\cup\{i\})-h(B\cup\{j\})\bigr).
    $
    Because \(h(S)\in[0,1]\), we have,
    $
        h(B\cup\{i\})-h(B\cup\{j\})\ge -1.
    $
    Hence
    \[
        \varepsilon\bigl(h(B\cup\{i\})-h(B\cup\{j\})\bigr)
        \ge
        -\varepsilon.
    \]
    Moreover, whenever \(i\) is ranked strictly above \(j\),
    \[
        p_i - p_j \ge \frac{1}{2n^2}.
    \]
    Therefore
    \[
        f(B\cup\{i\})-f(B\cup\{j\})
        \ge
        \frac{1}{2n^2}-\frac{1}{4n^2}
        >
        0.
    \]
    Thus \(f\) satisfies Prop.~\ref{prop:argf-boundedness}.

\end{enumerate}

\noindent Therefore, \(f\) is a function in ARGF.

\sectiondivider

\paragraph{Reduction to \textsc{Maximum Independent Set}:} Now define the costs by,
\[
c_i=p_i.
\]
These costs are nonnegative. For every \(S\subseteq N\), we obtain
\[
\mu(S)
=
f(S)-\sum_{i\in S}c_i
=
\left(\sum_{i\in S}p_i+\varepsilon h(S)\right)
-
\sum_{i\in S}p_i
=
\varepsilon h(S).
\]
Therefore maximizing \(\mu(S)\) is exactly equivalent to maximizing \(h(S)\), and hence exactly equivalent to solving \textsc{Maximum Independent Set} (MIS).


\end{proof}

\paragraph{Remark:} By using that MIS is hard to approximate up to a factor of $n^{1 - \delta}$, for all $\delta>0$, we obtain the second approximation impossibility by the same reasoning. (Alternatively, we present a simpler reduction of the \uMax problem to another NP-hard instance in Appendix \ref{sec:hardness_umax} - which proves NP-hardness, but not necessarily non-APX characteristic.)

\subsection{Approximation Algorithms for the ARGF}\label{sec:ApproximationAlgorithms}

\begin{table}[H]
\centering

\small
\begin{tabular}{@{}p{1.4cm}p{3.5cm}p{3.1cm}p{6.2cm}@{}}
\toprule
\textbf{Algorithm} & \textbf{Structure on $p_i$} & \textbf{Structure on $c_i$} & \textbf{Guarantee} \\
\midrule

Alg.~\ref{alg:prune} 
& Singleton consistent $f\in L\text{-ARGF},\ L\ge 1$.
& -
& $\lceil N/K\rceil$-approx.; $\bigO(N^{K+K_f})$. (Thm.~\ref{thm:approximation_L_greater_1}) \\
\addlinespace

Alg.~\ref{alg:cost_profile} 
& -
& $\delta$-separated $\epsilon$-bucket partition (Ass.~\ref{ass: cost_bucket})
& $\mu(\widehat S_C)\ge \mu(\bOPT)-\epsilon\,|\bOPT|$; $(1-\beta)$-approx. (Thm.~\ref{Thm: CostBucketingresult}) \\
\addlinespace



Alg. \ref{alg:argf_approx}
& $\swapGainFunc(n)\le\psi(n)$ (Def.~\ref{def:psi_upper_bound})
& $\min_{i\neq j}|c_i-c_j|\ge\epsilon_c$ (Ass.~\ref{def:discrete_continuum_costs})
& Exact $\bOPT$ in $\bigO(\mathsf{Poly}(N))$ (Thm. \ref{thm:constant_factor_param_approx}) \\
\addlinespace

\bottomrule
\end{tabular}
\caption{Approximation algorithms for the \uMax problem with ARGF aggregation functions: structural assumptions on competencies $p_i$ and costs $c_i$, and resulting tractability  guarantees.}
\label{tab:approx_algorithms_argf}
\end{table}

Given the NP-hardness of the \uMax problem as a consequence of Theorem \ref{thm:uMaxNPHardAPX}, specifically positioning outside of the APX hard class, we can infer that no constant factor approximation approximation is possible for our \uMax problem given this hardness property \cite{Hastad1996Clique,Zuckerman2007,DBLP:conf/approx/BravermanDSW24}. This motivates the identification of key structural properties of the \uMax problem to make it tractable, provided assumption on the structure of the problem.  To make the \uMax problem meaningfully tractable, we add structure to the \uMax problem by providing additional assumption on either the competency $p_i \in \seT{P}$ or cost $c_i \in \seT{C}$, or  both aspects in order to achieve computationally tractable or exact solutions to the problem - which we summarise in Table \ref{tab:approx_algorithms_argf}.

\subsubsection{Tractability of the \uMax Problem under Competency Structure ($p_i$)}

\paragraph{Lipschitz Competence Property:} Recall that when $f$ is an ARGF, then due to boundedness and the competency property, for all $S \subseteq \E\setminus\{i,j\}$ and $p_i \neq p_j$, we have,
\begin{align*}
    0 \leq 
    \frac{f(S \cup \{i\}) - f(S \cup \{j\})}{p_i - p_j}
    \leq 
    \max_{p_\ell \neq p_k} \left\{ \frac{1}{p_\ell - p_k} \right\}
    < \infty.
\end{align*}
This observation motivates the definition of a subclass of ARGF parametrized by a nonnegative constant $L$, which serves as an upper bound on the above ratio. We refer to this class as $L\textnormal{-ARGF}$. As we will demonstrate, this parameter characterizes the complexity of the \uMax problem.

\begin{definition}\label{def:L-lip}
\textbf{$L$-ARGF:} The class of $L\textnormal{-ARGF}$s satisfies the properties in Def.~\ref{def:ARGF} as well as the Lipschitz-type condition,
\[
    f(S \cup \{i\})\! -\! f(S \cup \{j\})\! \leq\! L \cdot (p_i\! -\! p_j),
\]
for all $i,j\! \in \!\mathcal{E}$ and all $S\! \subseteq\! \E\!\setminus\!\{i,j\}$ with $p_i \geq p_j$.
\end{definition}


\begin{definition} \label{def:singleton_consisency}
    \textbf{Singleton-Consistency:}
    Let $\mathcal{P} \subseteq \powSetB$ be a family of nonempty subsets of $[0,1]$
    and let $f : \mathcal{P} \to [0,1]$. We say $f$ is \emph{singleton-consistent} (extends the identity on singletons)
    if,
    \[
      f(\{p_i\}) = p_i \quad \text{for all } \{p_i\} \in \mathcal{P}.
    \]
\end{definition}

For a function $f \in L\textnormal{-ARGF}$, it is immediate that $f \in L'\textnormal{-ARGF}$ for all $L' \geq L$.  Hence, it is natural to define the Lipschitz constant of $f$ as the smallest value of $L$ for which the above inequality holds. In general, when $f \!\in\! L$-\textnormal{ARGF}, the problem in Eq. \eqref{sec:argf_description} reduces to maximizing a subclass of bounded, subadditive functions for which the computational feasibility can be characterized by $L$. Combined with the property of Def. \ref{def:singleton_consisency} we provide a means to make the general \uMax problem tractable.

\sectiondivider

\paragraph{The Singleton Consistent $L>1$ Regime:} In this regime, we show that the \uMax problem is harder than APX, in particular, there does not exist an $N^{1-\delta}$-approximation for any fixed constant $\delta > 0$, given $\mathrm{NP} \neq \mathrm{P}$. 

\begin{definition}\label{def:approx}
An algorithm $\mathcal{A}$ is an $\alpha(N)$-approximation algorithm for the \uMax problem if, for a given set of $N$ experts, it returns a feasible solution $\mathcal{A}(\E)$ such that
$
\alpha(N)\cdot \mu(\mathcal{A}(\E)) \geq  \mu\big(\bOPT(\E)\big),
$
where $\alpha(N)\geq 1$ is a function of $N$ and is referred to as the
approximation factor.
\end{definition}


To preprocess the agents, we first introduce the notion of a safe set.

\begin{definition}\label{def:activeset}
    \textbf{Safe Set:} A subset $\mathcal{S} \subseteq \mathcal{E}$ is called a safe set if $\max_{S \subseteq \mathcal{S} }\mu(S) = \max_{S \subseteq \mathcal{E}} \mu(S)$.
\end{definition}

According to the above definition, if a smaller safe set exists for the \uMax problem, the search space can be reduced by restricting to this safe set without incurring any optimality gap. 
Algorithm~\ref{alg:prune} presents a pruning procedure that provably identifies a safe set of the expert set, potentially reducing its size. 
Since the output of the pruning procedure is a safe set, throughout the remainder of the paper, we assume that $\E$, consisting of $N$ experts, denotes the set returned by Algorithm~\ref{alg:prune}.




\begin{lemma}\label{lemma:prune1}
    Let $\mathcal{Z}:=\{i\in\E | p_i\!-c_i\leq0\}$, then Algorithm~\ref{alg:prune} returns a safe set for the \uMax problem, as $\E\setminus \mathcal{Z}$ is a safe set.
\end{lemma}

\begin{proof}
    Suppose there is an expert $i\in S_\mu^\star(\E)$ with $p_i-c_i\leq0$, then by removing $i$ from the committee, we from a new committee: $S:=S_\mu^\star(\E)\setminus\{i\}$ and show that $\mu(S)\geq\mu(S_\mu^\star(\E))$. 
    \begin{align*}
       \mu(S) - \mu(S_\mu^\star(\E))&= f(S) - f(S_\mu^\star(\E))  + c_i\geq -f(\{i\}) +c_i= -p_i + c_i\geq0.
    \end{align*}
    The inequality is due to the subadditivity of the $f$. 
\end{proof}

\begin{algorithm}
\caption{Pruning sub-optimal experts}\label{alg:prune}
\begin{algorithmic}[1]
\State \textbf{Input:} $\mathcal{E}$, $f\in L$-ARGF, $\{c_i: i\in\mathcal{E}\}$, $\{p_i: i\in\mathcal{E}\}$
\State \textbf{Output:} Pruned $\mathcal{E}$
\State $\mathcal{E} \leftarrow \mathcal{E}\setminus \mathcal{Z}$, where $\mathcal{Z}\leftarrow\{i\in\E| \  p_i-c_i\leq 0\}$  \Comment{Based on Lemma \ref{lemma:prune1}}
\State $N\leftarrow|\mathcal{E}|$, sort $\mathcal{E}$ in an increasing order of costs, i.e., $c_1 \leq \cdots \leq c_N$.
\For{$j=N$ to $1$}
\State Compute $\mathcal{S}_{f}^{*}(\mathcal{E})$ and set $\mathcal{R}\leftarrow\{k\in\mathcal{E}\mid k<j,\ p_k\geq p_j\}$ \Comment{Computable in P.} 
\If{$\sum_{s\in\mathcal{S}_{f}^{*}(\mathcal{E})}c_s < \sum_{i\in\mathcal{R}}c_i$}
    \State $\mathcal{E}\leftarrow\mathcal{E}\setminus\{j\}$ \Comment{See Lemma \ref{lemma:helper2} in Appendix.} 
\EndIf
\EndFor

\State $N\leftarrow|\mathcal{E}|$, sort the experts in $\mathcal{E}$ according to $L  p_1-c_1 \geq \cdots \geq L p_N-c_N$.
\For{$j=N$ to $1$}
    \State Compute $S_f^\star(\mathcal{E})$ and set $\mathcal{Y}\leftarrow \{k\in \E\mid k<j, c_k \leq c_j\}$ \Comment{See Lemma \ref{lemma:helper3} in Appendix.}
    \If{$\sum_{s\in S_f^\star(\mathcal{E})} c_s < \sum_{i\in \mathcal{Y}} c_i$}
        \State $\mathcal{E} \leftarrow \mathcal{E}\setminus \{j\}$
    \EndIf
\EndFor

\State \Return $\mathcal{E}$
\end{algorithmic}
\end{algorithm}

We present polynomial-time algorithms for approximating the \uMax problem when $L\geq 1$. The proposed algorithms are based on an enumeration approach that exploits the problem’s subadditive structure to provide provable approximation guarantees, with the approximation ratio improving at the cost of higher computational complexity.

\begin{theorem}\label{thm:approximation_L_greater_1}
    Suppose that $f \in$ $L$\textnormal{-ARGF} with $L\geq1$. Then, the following results hold.
\begin{enumerate}
    \item For a fixed integer $K$. Consider the algorithm that enumerates all subsets \(S\subseteq \E=[N]\) with \(|S|\le K\) in $\bigO(N^{K+K_f})$ and returns
$
\widehat{S}_K \in
\arg\max_{{S\subseteq \E, |S|\le K}} \mu(S).
$
This algorithm achieves a $(K/N)$-approximation.

    \item Partition $\E$ into subsets $B_1,\dots B_\ell$ with $\ell = \Omega(\lceil N / \log(N) \rceil$. Then, the algorithm that returns
    $
    \widehat{S} \in \max_{l \in \ell} \max_{S \subseteq B_l}\mu(S),
    $
    achieves a $\Omega(log(N)/(N))$-approximation in $\bigO(N^2 / \log(N))$ if $f$ can be evaluated in constant time, i.e. $K_f = 0$.
\end{enumerate}
\end{theorem}

 \begin{proof}

1. If \(\mu(\bOPT(\E))=0\). This is a trivial case in which the empty set is optimal because \(\mu(\emptyset)=0\), and thus the enumeration algorithm is exact, i.e., $\widehat{S}_k=\emptyset$. 
Therefore, it is reasonable to assume \(\mu(\bOPT(\E))>0\). 
For simplicity, in the remainder, we use $\bOPT$ to denote $\bOPT(\E)$.
In this case, we partition \(\bOPT\) into disjoint blocks of size at most $K$, denoted by
\[
B_1,\dots,B_\ell \quad
\text{such that}
\quad|B_l|\le K
\qquad
\text{for all }l=1,\dots,\ell.
\]
This can be done with
\[
\ell=\Big\lceil \frac{|\bOPT|}{K}\Big\rceil
\le
\Big\lceil \frac{N}{K}\Big\rceil.
\]
 Since the blocks are disjoint and \(f\) is subadditive, then
\[
f(\bOPT)
=
f\Big(\bigcup_{l=1}^\ell B_l\Big)
\le
\sum_{l=1}^\ell f(B_l).
\]
Moreover, we rewrite the cost term via
$
\sum_{i\in \bOPT}c_i
=
\sum_{l=1}^\ell \sum_{i\in B_l} c_i.
$
Therefore,
\[
\mu(\bOPT)
=
f(\bOPT)-\sum_{i\in \bOPT}c_i
\le
\sum_{l=1}^\ell f(B_l)
-
\sum_{l=1}^\ell \sum_{i\in B_l}c_i
=
\sum_{l=1}^\ell \mu(B_l).
\]
Since the algorithm enumerates every set of size at most \(K\), it considers each block \(B_l\). Hence
\[
\mu(\widehat{S}_K)
\ge
\max_{l=1,\dots,\ell}\mu(B_l).
\]
Thus,
\[
\mu(\bOPT)
\le
\sum_{l=1}^\ell \mu(B_\ell)
\le
\ell \max_{l=1,\dots,\ell}\mu(B_l)
\le
\ell\,\mu(\widehat{S}_K)\le
\left\lceil \frac{N}{K}\right\rceil\mu(\widehat{S}_K),
\]
which yields the $\frac{1}{\ell} \geq \lceil \frac{K}{N} \rceil$-approximation factor.
The number of evaluated subsets is
$
\sum_{k=0}^K \binom{N}{k}
\in
\bigO(N^K)
$, while an evaluation of $f(S)$ takes at most time in the order of $\bigO(N^{K_f})$.



2. The blocks partition \(S^\star\) into the disjoint pieces
\(S^\star\cap B_1,\dots,S^\star\cap B_\ell\). Subadditivity of \(f\) over this disjoint union and
additivity of the cost gives,
\[
    \mu(S^\star)
    =f(S^\star)-\sum_{i\in S^\star}c_i
    \ \le\
    \sum_{l=1}^\ell\Bigl(f(S^\star\cap B_l)-\!\!\sum_{i\in S^\star\cap B_l}\!\! c_i\Bigr)
    =\sum_{l=1}^\ell \mu(S^\star\cap B_l).
\]
By averaging there is a block index \(l^\star\) with
\[
    \mu(S^\star\cap B_{l^\star})
    \ \ge\
    \frac1\ell\sum_{l=1}^\ell\mu(S^\star\cap B_l)
    \ \ge\
    \frac{\mu(S^\star)}{\ell}.
\]
Since, \(S^\star\cap B_{l^\star}\subseteq B_{l^\star}\), this set is one of the subsets
enumerated while the algorithm processes block \(B_{l^\star}\). Hence the value retained by
the algorithm satisfies
\[
    \mu(\widehat{S})
    \ \ge\ \mu(S^\star\cap B_{l^\star})
    \ \ge\ \frac{\mu(S^\star)}{\ell},
\]
and substituting \(\ell=\lceil N/\log(N)\rceil\) proves the approximation bound. Solving a block with $\log(N)$-members can be solved via brute force in $\bigO(N)$. Since, we have $\ell = \bigO(N/\log(N))$ blocks, the claimed runtime holds. To solve a $log(N)$-sized set in poly-time via brute force, we additionally require that evaluating $f$ is feasible in constant time. Suppose this requires at most $C$ steps, where $C$ is a constant. Then, we just need to adjust the partitioning by setting $\ell = C \cdot \lceil \log(N) / N \rceil$, so that every $B_l$ has only at most $\log(N)/C$ elements. 
\end{proof}

\sectiondivider

\paragraph{The Singleton Consistent $L < 1$ Regime:} When the Lipschitz parameter satisfies $L < 1$, the $L$-ARGF condition at the empty context forces all agents to share a common competency, and the competency property then forces the value oracle to be symmetric (depending only on the cardinality of the committee). In this collapsed setting the \uMax problem admits an exact polynomial-time solution: by Lemma~\ref{lem:uMaxLP1}, the optimal committee is a minimum-cost prefix for some cardinality, computable in $\bigO(N \log N)$ time ($\bigO(N)$ if costs are pre-sorted). We note that this is a degenerate slice of the problem rather than a genuine complexity regime: it is precisely the symmetric-competency case in which the heterogeneity driving the hardness of Theorem~\ref{thm:uMaxNPHardAPX} is absent.

\begin{lemma}\label{lem:uMaxLP1}
Let $f \in L\textnormal{-ARGF}$ with $L < 1$ and is singleton consistent (Def. \ref{def:singleton_consisency}). Then the \uMax problem is in $\mathrm{P}$; in particular, an optimal committee can be found in $\bigO(N \log N)$ time.
\end{lemma}

\begin{proof}
We first show that $L<1$ and singleton consistency (Def. \ref{def:singleton_consisency}) forces all competencies to be equal. Suppose, for contradiction, that there exist $i,j\in\E$ with $p_i > p_j$. Applying the $L$-ARGF condition (Def.~\ref{def:L-lip}) with the empty context $S=\emptyset$ gives
\[
    f(\{i\}) - f(\{j\}) \le L\,(p_i - p_j),
\]
and by the anchoring property (Prop.~\ref{prop:argf-anchoring}) and singleton consistency (Def. \ref{def:singleton_consisency}), $f(\{i\})=p_i$ and $f(\{j\})=p_j$, so
\[
    p_i - p_j \le L\,(p_i - p_j).
\]
Since $p_i - p_j > 0$, dividing through yields $1 \le L$, contradicting $L<1$. Hence no such pair exists and $p_i = p_j$ for all $i,j\in\E$; denote this common value by $p$. Next, fix any $i,j\in\E$ and any $S\subseteq\E\setminus\{i,j\}$. Since $p_i=p_j$, the $L$-ARGF condition applies with $p_i\ge p_j$ and gives $f(S\cup\{i\})-f(S\cup\{j\}) \le L\cdot 0 = 0$, while the competency property (Prop.~\ref{prop:argf-competency}) applied with $p_i\ge p_j$ gives the reverse inequality $f(S\cup\{i\})-f(S\cup\{j\}) \ge 0$; combining the two, $f(S\cup\{i\}) = f(S\cup\{j\})$ for all $i,j,S$. It follows by successive single-element exchanges that $f(S)$ depends only on $|S|$, so there exists $g:\{0,\dots,N\}\to[0,1]$ with $f(S)=g(|S|)$ for every $S\subseteq\E$ and, by anchoring, $g(0)=f(\emptyset)=0$. Consequently, for any committee $S$,
\[
    \mu(S) = f(S) - \sum_{i\in S} c_i = g(|S|) - \sum_{i\in S} c_i,
\]
so for a fixed cardinality $n$ the value $g(n)$ is constant and maximizing $\mu(S)$ over $\{S:|S|=n\}$ is equivalent to minimizing $\sum_{i\in S} c_i$ over the same collection, which is achieved by selecting the $n$ cheapest agents. Sorting the agents once by cost in non-decreasing order $c_{(1)}\le\cdots\le c_{(N)}$, the optimal cardinality-$n$ committee is $S_n^\star=\{(1),\dots,(n)\}$ with cost $\sum_{k=1}^n c_{(k)}$, and the global optimum is obtained by evaluating
\[
    \widehat{S} \in \argmax_{n\in\{0,\dots,N\}} \left\{ g(n) - \sum_{k=1}^n c_{(k)} \right\}.
\]
This requires one $\bigO(N\log N)$ sort of the costs plus $N+1$ evaluations of $g$ and prefix sums computable in constant time each, so the \uMax problem is solved exactly in $\bigO(N\log N)$ time (or $\bigO(N)$ if the costs are pre-sorted), establishing membership in $\mathrm{P}$.
\end{proof}

\sectiondivider

Note that the ARGF class possesses richer structural properties than mere subadditivity. This enables us to design algorithms for the associated \uMax problem with improved, instance-dependent approximation guarantees under mild additional assumptions on the problem parameters, such as costs or competencies, thereby allowing us to go beyond the strong inapproximability results. Furthermore, in addition, it is key to note that when the competency structure of the system is equal or approximately equal, the problem reduces to optimisation over ARGF itself with less influence from additive costs - we provide additional discussion of this property in the Appendices \ref{sec:argf_uniform_compentency} \& \ref{sec:argf_approx_equal_compentency}.



\subsubsection{Tractability of the \uMax Problem under Cost Structure ($c_i$)}

\paragraph{Cost Bucketing:} We introduce additional mild structural assumptions under which we develop algorithms with improved approximation guarantees. The first assumption states that experts can be partitioned into clusters/buckets such that experts within the same cluster have relatively similar costs. This assumption is motivated by the observation that, in many collaborative prediction applications, experts naturally exhibit cost similarities due to shared characteristics, such as expertise level, organizational affiliation, geographic location, or resource requirements. Therefore, expert costs are unlikely to be completely heterogeneous \cite{vinella2022crowdsourcing,zhang2015active}. Exploiting this structural regularity enables the development of more effective algorithms. 
Notably, the clustering properties and results established in this section will be used in the subsequent section, in which the learner has no prior knowledge of the individual competencies and costs.


\begin{assumption}\label{ass: cost_bucket}
A partition $\mathcal{B}=\{B_1,\dots,B_\ell\}$ of the experts \(\E\) is an \(\epsilon\)-cost-bucket partition for some $\epsilon\geq0$ if
$
    \max_{t\in[\ell]}\max_{i,j\in B_t}|c_i-c_j|\le \epsilon.
$
Furthermore, it is said to be \(\delta\)-separated if the distance between any two distinct buckets \(B_s, B_t \in \mathcal{B}\) is at least \(\delta\)
, i.e., 
$\min_{i\in B_s, j\in B_t} |c_i-c_j|\geq \delta.$
\end{assumption}

Under this assumption, for each bucket $B_t \in \mathcal{B}$, let $\{p_{t,1}, \ldots, p_{t,|B_t|}\}$ denotes the competencies of the experts in $B_t$. We assume that the competencies are sorted in non-increasing order, i.e.,
$
p_{t,1} \geq \cdots \geq p_{t,|B_t|}.
$
Furthermore, we define a \textit{cost profile} associated with the partition $\mathcal{B}$ as a 
vector $\mathbf x=(x_1,\dots,x_\ell)$ such that $x_t$ is an integer satisfying
$0 \leq x_t \leq |B_t|$. 
Given a cost profile $\mathbf{x}$, let $Q_C(\mathbf{x})$ denote the committee, 
which consists of the $x_t$ most competent experts from each bucket $B_t \in \mathcal{B}$.
We refer to \(Q_C(\mathbf{x})\) as the \textit{competency prefix} associated with the profile 
\(\mathbf{x}\). 
Algorithm~\ref{alg:cost_profile} presents the cost-bucket procedure, which returns the committee with the highest competency prefix.


\begin{definition} \label{def:cost_bucket_profile}
    \textbf{Cost-Bucket Profile:} Given an \(\epsilon\)-cost-bucket partition $\mathcal{B} = \{B_1,\dots,B_\ell\}$, for a set $S \subseteq \mathcal{E}$, a cost-bucket profile of set $S$ corresponds to a \textit{cost profile} $x(S) = (x_1,\dots,x_\ell) := (| S \cap B_1 |, \dots, |S \cap B_\ell|)$.
\end{definition}

\begin{algorithm}[h]
\caption{Cost-Bucket Profile Algorithm}\label{alg:cost_profile}
\begin{algorithmic}[1]
\Require Expert set $\mathcal{E}$, $(\mathbf p, \mathbf c)$, cost-bucket partition \(\mathcal B=\{B_1,\dots,B_\ell\}\)
\For{each bucket \(B_t\)}
    \State Sort experts in \(B_t\) in non-increasing order according to their competencies.
\EndFor
\For{each profile \(\mathbf x\in\{0,\dots,|B_1|\}\times\cdots\times\{0,\dots,|B_\ell|\}\)}
    \State Form the competency prefix of profile $\mathbf x$, i.e., \(Q_C(\mathbf x)\). 
    \State Evaluate \(\mu\big(Q_C(\mathbf x)\big)\).
\EndFor
\State \Return \(\widehat S_C\in\argmax_{\mathbf x} \mu\big(Q_C(\mathbf x \big)\).
\end{algorithmic}
\end{algorithm}


\begin{theorem}\label{Thm: CostBucketingresult}
Suppose \(\E\) admits an $\delta$-separated \(\epsilon\)-cost-bucket partition \(\mathcal{B}\). Then Algorithm \ref{alg:cost_profile} returns a set \(\widehat S_C\subseteq \E\) in $\bigO(N^{k+K_f})$, where $k\in \bigO(1+\frac{1}{\delta})$, satisfying
$
    \mu(\widehat S_C)
    \ge
    \mu\big(\bOPT(\E)\big)-\epsilon |\bOPT(\E)|.
$
Consequently, if
    $\epsilon |\bOPT(\E)|\le \beta \cdot \mu\big(\bOPT(\E)\big)$
for some \(\beta\in(0,1)\), then
$
    \mu(\widehat S_C)
    \ge
    (1-\beta) \cdot \mu\big(\bOPT(\E)\big).
$
\end{theorem}

\begin{proof}[Proof of Theorem \ref{Thm: CostBucketingresult}]
    We first establish an auxiliary result. For that, we define the notion of a cost-bucket profile (Def. \ref{def:cost_bucket_profile}) as a generalization of a cost-profile with respect to a set $S \in \mathcal{E}$.
    
    Let $\mathcal{B}$ be a $\delta$-separated $\epsilon$-cost bucket partition of $\mathcal{E} = [N]$. For every set \(S\subseteq \E\), let \(x(S)\) be its cost-bucket profile. We claim that
    \[
        \mu\big(Q_C(x(S))\big)\ge \mu(S)-\epsilon |S|.
    \]
    Indeed, the committee \(Q_C(x(S))\) is obtained from \(S\) by replacing, inside each bucket \(B_t\), the selected experts by the same number of most competent experts from that bucket. By the competency property, each such replacement weakly increases the value \(f\). Hence
    \[
        f(Q_C(x(S)))\ge f(S).
    \]
    On the other hand, costs inside each bucket differ by at most \(\epsilon\). Therefore, replacing \(|S\cap B_t|\) experts inside \(B_t\) can increase the total cost by at most \(\epsilon |S\cap B_t|\). Summing over all buckets gives
    \[
        \sum_{i\in Q_C(x(S))}c_i
        \le
        \sum_{i\in S}c_i+\epsilon |S|.
    \]
    Combining the two inequalities yields
    \[
        \mu(Q_C(x(S)))
        \ge
        \mu(S)-\epsilon |S|.
    \]

    Before enumeration, we sort them in $\bigO(N \log(N))$. Further, we evaluate the number of computed profiles to be in the order of $\prod_{t\in \ell} (|B_t|+1) \leq \bigO(N^\ell)$. For $\ell$ to be constant, we require the $\delta$-separation assumption. Order the cost blocks increasingly by cost. For each block \(B_t\), let
    \(
    a_t:=\min_{i\in B_t} c_i.
    \) 
    By the \(\delta\)-separation assumption, consecutive blocks satisfy
    \[
    a_{t+1}\ge a_t+\delta
    \qquad
    \text{for all }t=1,\dots,\ell-1.
    \]
    By induction, we have
    \(
    a_\ell\ge a_1+(\ell-1)\delta.
    \) 
    Since all active costs lie in an interval of length $R_c\leq1$, we also have
    $
    a_\ell-a_1\le R_c\leq1.
    $
    Combining the two inequalities gives
    \[
    (\ell-1)\delta\le 1 \implies\ell\le 1+\frac{1}{\delta}.
    \]
    Furthermore, we require at most time $N^{K_f}$ for any evaluation of $f$. Thus the algorithm runs in $\bigO(N^{\ell+K_f})$ with $\ell = \bigO(1+\frac{1}{\delta})$.

    Finally, apply the above to an optimal committee \(\bOPT(\E)\). 
    The profile \(x(\bOPT(\E))\) is considered by the algorithm, and therefore
    \[
        \mu(\widehat S_C)
        \ge
        \mu(Q_C(x(\bOPT(\E))))
        \ge
        \mu(\bOPT(\E))-\epsilon |\bOPT(\E)|.
    \]
    If \(\epsilon |\bOPT(\E)|\le \beta \mu(\bOPT(\E))\), then,
    \(
        \mu(\widehat S_C)
        \ge
        (1-\beta) \cdot \mu(\bOPT(\E)).
    \)
\end{proof}

\subsubsection{Tractability of \uMax under Cost-Competency Structure $(c_i, p_i)$} 

\paragraph{Cost Gap and Diminishing Finite Variation:} We impose two realistic assumptions on the overall problem to obtain tractable optimisation results with respect to the \textsc{$\mu$-Max} problem with an ARGF value oracle. The assumptions serves both as a means to create a tractable version of the NP-hard result of the \textsc{$\mu$-Max} problem. Specifically, Lemma \ref{lem:exclusion_cost_limit} provides a simple specification such that limits the possibility of any solution lying outside the exclusion limit $|\bOPT| > \exclusionLimit$, so long as we fix $\underline{c}$ for subset size growing to the order of $N$, which can be trivially observed. Def. \ref{def:discrete_continuum_costs} provides another property which can make the computation of $\bOPT$ more efficient and tractable, as governed by Lemma \ref{lem:n_min_cost_optimal_argf}.

\sectiondivider

\begin{definition} \label{ass:lower_bound_on_costs}
    \textbf{Lower bound on Costs:} For all costs $c_i$ corresponding to $i$, there exists some universal $\underline{c} \in \mathbb{R}^+$ such that $c_i > \underline{c} > 0$.
\end{definition}

Def. \ref{ass:lower_bound_on_costs} assumes that the cost for each agent's service cannot fall below a certain non-zero minimum. Which means that any effort introduced by the agent will incur at least some internal cost (avoiding trivial additions to the $\bOPT$ with respect to Prop. \ref{prop:argf-competency}).

\begin{lemma} \label{lem:exclusion_cost_limit}
    \textbf{Exclusion Limit $\exclusionLimit$:} Given a lower bound on $c_i$ such that $c_i > \underline{c} \in \mathbb{R}, \forall c_i \in \setC$, there exists an exclusion limit $\exclusionLimit$, restricting the cardinality of the optimal subset $\bOPT$ such that, $|\bOPT| \leq \exclusionLimit \leq 1 / \underline{c}$. 
\end{lemma}

\begin{proof}
    Each inclusion of an agent to a candidate solution, denoted as $\widehat{\bOPT}$ involves a cost of at least $\underline{c}N_c$, where $N_c = |\widehat{\bOPT}|$. Given the subtractive structure of $\mu(\bB)$ where $ \mu(\bB) = f(\bB) - \sum_{i}^{N_c} c_i$, if $\underline{c}N_c \geq f(\bB_f^*)$, then it is not possible to obtain further increase in $\mu(\bB)$, since the total cost of adding agents is lower bounded by at least $\underline{c}N_c$, thereby setting a hard limit on the cardinality, $|\bOPT|$. Furthermore, given the condition the ARGF is upper-bounded $f(\bB) \leq 1$ (Prop. \ref{prop:argf-boundedness}), increasing the subset size greater than a certain limit will only yield gradual decrease in $\mu$. We designate this threshold as $N'_c = f(\bB)/\sum_{i=1}^{|\bB|} c_i$, which is upper bounded by $N'_c \leq 1/\underline{c}$, without loss of generality. 
\end{proof}

\sectiondivider

\begin{definition} \label{def:discrete_continuum_costs}
    \textbf{Discrete Continuum of Costs:}
    \( c_i \in \setC \), where $\setC$ is a discrete set such that,
    \[
    \min_{i, j \in \setB}|c_i - c_j| \geq \epsilon_c, \quad \epsilon_c \in \mathbb{R}^+.
    \]    
\end{definition}

Def. \ref{def:discrete_continuum_costs} illustrates that the points in $\setC$ are spaced by a positive lower bound, but the gap can be arbitrarily small. This reflects that the economic reality that pricing via currency. Products are typically priced in discrete units (e.g. cents), with the minimal price difference between two products bounded by the smallest unit of currency.

\begin{figure}[H]
    \centering
    \includegraphics[width=0.65\linewidth]{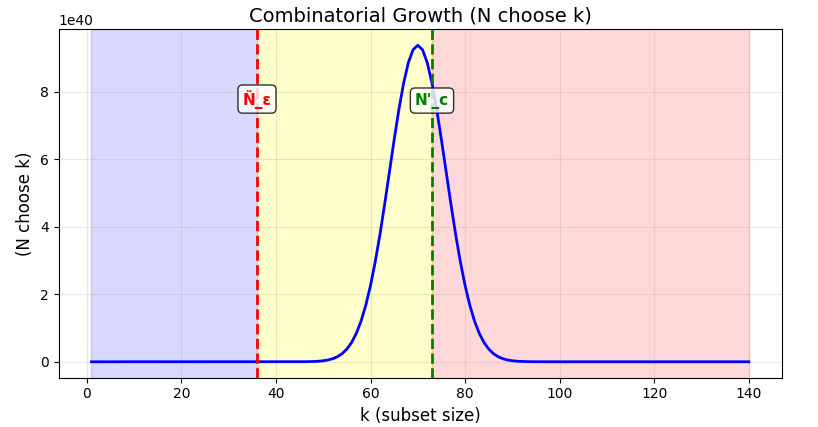}
    \caption{An illustration of the exclusion limit $\exclusionLimit$ and cost-dominant threshold $\costDomThresh$. Any candidate solution $\bB$ of subset size $|\bB| \deF k > \exclusionLimit$ cannot be the optimal solution $\bOPT$ and is excluded from consideration (as indicated in the red region). Any candidate solution $\bB$ of subset size $k > \costDomThresh$, a polynomial time solution exists to compute the the optimal solution for any given size $|\bB| > \costDomThresh$ (as indicated in the yellow region). Note that given the discrete cost constraints of Def. \ref{def:discrete_continuum_costs}, these $\exclusionLimit$ and  $\costDomThresh$ do not scale with N.}
    \label{fig:combinatorial_limits_argf}
\end{figure}

Given any subset $\bB \subseteq \setB$, let $\swapGainFunc(n)$ represent the maximum gain from any swap of two elements $i \in \bB$ and $j \notin \bB$ of a subset of the size $|\bB| = n < N$, denoted as $\swapGainFunc(n)$, where specifically,

\begin{align}
    \swapGainFunc(n) \deF \max_{|\bB| = n} \left( \max_{i \in \bB, j \notin \bB } \left(f(\bB \setminus i  \cup j ) - f(\bB)\right) \right).
\end{align}

\begin{lemma}\label{lem:n_min_cost_optimal_argf}
    \textbf{Minimum Cost Optimality:}
    Fix a cardinality \(n\).  Suppose the costs satisfy
    \[
    \min_{i\neq j}|c_i-c_j|\;\ge\;\epsilon_c>0
    \]
    and that the value oracle obeys the uniform magnitude bound
    \[
    \swapGainFunc(n)
    \;\deF\;
    \max_{|B|=n}\max_{i\in B,\,j\notin B}
    \bigl|f(B\setminus\{i\}\cup\{j\})-f(B)\bigr|
    \;\le\;\psi(n).
    \]
    If in addition
    \[
    \epsilon_c\;>\;n\cdot\psi(n),
    \]
    then the unique optimal solution of the fixed-cardinality problem is the pure minimum-cost set:
    \[
    (\bOPT)_n
    \;=\;
    \argmax_{|B|=n}\utlA(B)
    \;=\;
    \argmin_{|B|=n}\sum_{i\in B}c_i.
    \]
\end{lemma}

\begin{proof}
    Let \(S^*\) be a minimum-cost set of size \(n\) and let \(T\) be an arbitrary set of the same cardinality with \(T\neq S^*\).  
    By the discrete-gap assumption,
    \[
    \sum_{i\in T}c_i-\sum_{i\in S^*}c_i\;\ge\;\epsilon_c.
    \]
    Any two \(n\)-sets can be transformed into each other by a sequence of at most \(n\) successive swap operations
    \[
    S^*=B_0
    \;\xrightarrow{\swaP}\;
    B_1
    \;\xrightarrow{\swaP}\;
    \dots
    \;\xrightarrow{\swaP}\;
    B_k=T,
    \qquad k\le n,
    \]
    where \(\swaP(B,i,j)=(B\setminus\{i\})\cup\{j\}\).  
    Along this path the definition of \(\swapGainFunc(n)\) yields the telescoping estimate
    \begin{align*}
    \bigl|f(T)-f(S^*)\bigr|
    &=
    \Bigl|\sum_{r=0}^{k-1}\bigl(f(B_{r+1})-f(B_r)\bigr)\Bigr|
    \;\le\;
    \sum_{r=0}^{k-1}\bigl|f(B_{r+1})-f(B_r)\bigr|
    \;\le\;
    k\cdot\swapGainFunc(n)
    \;\le\;
    n\cdot\psi(n).
    \end{align*}
    Consequently the difference in net utility satisfies
    \begin{align*}
    \utlA(T)-\utlA(S^*)
    &=
    \bigl(f(T)-f(S^*)\bigr)
    -
    \Bigl(\sum_{i\in T}c_i-\sum_{i\in S^*}c_i\Bigr)
    \;\le\;
    n\cdot\psi(n)-\epsilon_c.
    \end{align*}
    The hypothesis \(\epsilon_c>n\cdot\psi(n)\) forces the right-hand side to be strictly negative, so
    \[
    \utlA(T)<\utlA(S^*).
    \]
    Since \(T\) was arbitrary, \(S^*\) is the unique maximiser of \(\utlA\) among all sets of size \(n\), i.e.
    \[
    (\bOPT)_n=S^*=\argmin_{|B|=n}\sum_{i\in B}c_i.
    \]
\end{proof}

\paragraph{Remark.}
The same conclusion holds under the slightly weaker hypothesis $\epsilon_c\;>\;n\cdot\swapGainFunc(n)$, where \(\swapGainFunc(n)\) is the exact maximum absolute change caused by any single swap on any \(n\)-set.  The function \(\psi(n)\) is simply any convenient upper bound on \(\swapGainFunc(n)\).

\sectiondivider

\begin{lemma} \label{lem:costDomThresh}
    \textbf{Cost Dominant Threshold $\costDomThresh$:} Given a cost gap, $\min_{i, j \in \setB}|c_i - c_j| \geq \epsilon_c$, and diminishing change property as specified by Def. \ref{def:psi_upper_bound}, as $N$ grows indefinitely, there exists a cost dominant threshold, $\costDomThresh$, such that for any $k > \costDomThresh$,
    \begin{align}
        \argmax_{|\bB| = k} \left( \aRGF(\bB) - \sum_{i \in \bB} c_i \right)  = \argmin_{|\bB| = k}  \sum_{i \in \bB} c_i.
    \end{align}
\end{lemma}

\begin{proof}
    As the number of agents $N$ get arbitrarily large, for any $(\bB)_n$, denoting a subset of size $n$ selected agents, the swapping of $i$ with $j$ is always less that its in the value oracle $f$, which would not marginally offset the change in cost. Via Lem. \ref{lem:n_min_cost_optimal_argf}, we can therefore use the minimum cost solution solution as a valid solution for the utility oracle solution for $(\bB^*)_n$, and find this minimum cost solution iterating from $n = \costDomThresh \to N$. 
\end{proof}

\sectiondivider

Lem. \ref{lem:costDomThresh} states that for any problem, $(\bOPT)_n$, satisfying $\costDomThresh \leq n$, the solution to the \textit{utility oracle} is the same as the constrained cost-minimising solution. Therefore, as the problem scales arbitrarily large, such that $\costDomThresh \leq N$, the computational cost to compute the optimal solution solution to $(\bB^*)_n$ does not scale, beyond $n \geq \costDomThresh$, and the problem scales polynomially with respect to the input size. Lem. \ref{lem:n_min_cost_optimal_argf} provides a powerful method to leverage a heuristic to solve a sub-problem $(\bB^*)_n$ in linear time. However, in order for this heuristic to return the $(\bB^*)_n$ the additional contraction property from Def. \ref{def:psi_upper_bound} must hold, in addition to Def. \ref{def:discrete_continuum_costs}. Nevertheless, for ARGF models, the contraction such that, Def. \ref{def:psi_upper_bound} holds is not guaranteed, as ARGF holds no specific stipulation. To generalize this concept, we desire that a in $\swapGainFunc(n)$ to be asymptotically diminishing, that is specifically, $\psi(n) \geq \swapGainFunc(n)/n$ and $\lim_{n\to \infty}\psi(n) = 0$.

\begin{figure}
    \centering
    \includegraphics[width=0.6\linewidth]{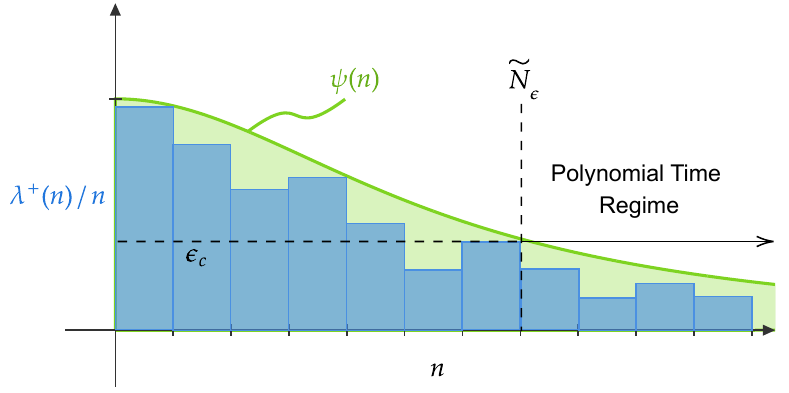}
    \caption{\textbf{Cost Dominant Threshold:} The illustration reflects the argument of Lem. \ref{lem:costDomThresh}. We compare $\swapGainFunc(n)$ with respect to $\minGapC$. When $\swapGainFunc(n) \leq \minGapC$, we can compute $(\bOPT)_n$ in polynomial time by iterating the minimum cost solution trivially. With a decreasing upper envelope, $\psi(n)$ constraining the behaviour of $\swapGainFunc(n)/n$, such that $\swapGainFunc(n)/n \leq \psi(n)$, the problem is no longer combinatorial complex to optimise when $n \geq \costDomThresh$, as $\swapGainFunc(n) \leq \minGapC$ is enforced by $\psi(n)$.}
    \label{fig:placeholder}
\end{figure}

\begin{definition}\label{def:psi_upper_bound}
    \textbf{Diminishing Finite Variations:}
    An ARGF family exhibits \emph{diminishing finite variations} if
    there exists a non-increasing function $\psi:\mathbb{N}\to\mathbb{R}_{+}$,
    independent of the instance parameters
    \((\seT{C},\seT{P})\) and the ground-set size \(N\), such that, for
    every \(N\in\mathbb{N}\) and every \(1\leq n<N\),
    \[
        \swapGainFunc(n)
        \deF
        \max_{\substack{\bB\subseteq\setB,\;|\bB|=n\\
                        i\in\bB,\;j\in\setB\setminus\bB}}
        \left|
            f\bigl((\bB\setminus\{i\})\cup\{j\}\bigr)-f(\bB)
        \right|
        \leq \psi(n).
    \]
    The envelope additionally satisfies $\lim_{n\to\infty}n\psi(n)=0$.
\end{definition}

\begin{lemma}\label{lem:polyMajVote}
    \textbf{Polynomial-Time Solution to \(\netUtilFunc^*\):}
    Under Assumption~\ref{def:discrete_continuum_costs} and
    Definition~\ref{def:psi_upper_bound}, suppose that the cost gap
    \(\epsilon_c\) and the finite-variation envelope \(\psi\) are fixed
    independently of \(N\), and that the ARGF value oracle \(f\) is
    polynomial-time computable. Then there exists a constant
    cost-dominant threshold \(\costDomThresh\), independent of \(N\),
    such that an optimal solution
    \[
        \bOPT\in
        \argmax_{\bB\subseteq\setB}
        \left(
            f(\bB)-\sum_{i\in\bB}c_i
        \right)
    \]
    can be computed in time polynomial in \(N\).
\end{lemma}

\begin{proof}
    Since
    \[
        \lim_{n\to\infty}n\psi(n)=0
    \]
    and \(\epsilon_c>0\) is fixed, there exists a finite integer
    \(\costDomThresh\), independent of \(N\), such that
    \[
        n\psi(n)<\epsilon_c
        \qquad
        \text{for every }n>\costDomThresh.
    \]
    For each cardinality \(n\), define the fixed-cardinality optimum
    \[
        (\bOPT)_n
        \in
        \argmax_{\substack{B\subseteq\setB\\|B|=n}}
        \left(
            f(B)-\sum_{i\in B}c_i
        \right).
    \]

    Sort the agents in nondecreasing order of cost $c_{(1)}<c_{(2)}<\cdots<c_{(N)}$, where strict inequalities follow from the cost-separation assumption. For every \(n\), let
    \[
        L_n\deF\{(1),\ldots,(n)\}
    \]
    be the unique minimum-cost subset of cardinality \(n\). Fix \(n>\costDomThresh\), and consider an arbitrary \(n\)-element
    set \(T\neq L_n\). By the cost-separation assumption and the
    minimum-cost property of \(L_n\),
    \[
        \sum_{i\in T}c_i-\sum_{i\in L_n}c_i
        \geq\epsilon_c.
    \]
    Moreover, \(L_n\) can be transformed into \(T\) by at most \(n\)
    swaps. Since the absolute change in \(f\) produced by each swap is
    at most \(\psi(n)\), the telescoping argument of
    Lem.~\ref{lem:n_min_cost_optimal_argf} gives
    \[
        f(T)-f(L_n)
        \leq
        |f(T)-f(L_n)|
        \leq n\psi(n).
    \]
    Therefore,
    \begin{align}
        \netUtilFunc(T)-\netUtilFunc(L_n)
        &=
        f(T)-f(L_n)
        -
        \left(
            \sum_{i\in T}c_i-\sum_{i\in L_n}c_i
        \right) \\
        &\leq n\psi(n)-\epsilon_c
        <0.
    \end{align}
    Hence, for every \(n>\costDomThresh\),
    \[
        (\bOPT)_n=L_n.
    \]
    Thus, beyond the fixed threshold, the fixed-cardinality problem no
    longer requires a combinatorial search: it suffices to evaluate
    the single minimum-cost set \(L_n\).

    The unrestricted problem decomposes by cardinality as
    \[
        \max_{B\subseteq\setB}\netUtilFunc(B)
        =
        \max_{0\leq n\leq N}
        \max_{\substack{B\subseteq\setB\\|B|=n}}
        \netUtilFunc(B).
    \]
    An exact algorithm therefore proceeds by first sorting the agents in nondecreasing order of cost. For each cardinality \(0\leq n\leq \min\{\costDomThresh,N\}\), the algorithm enumerates and evaluates every \(n\)-element subset. For each remaining cardinality \(\costDomThresh<n\leq N\), it evaluates only the minimum-cost prefix \(L_n\), consisting of the \(n\) lowest-cost agents. Finally, it returns the candidate subset attaining the greatest net utility. The number of value-oracle evaluations is at most,
    
    \[
        \sum_{n=0}^{\costDomThresh}\binom{N}{n}
        +(N-\costDomThresh)
        =
        O(N^{\costDomThresh}+N).
    \]
    Sorting takes \(O(N\log N)\) time. Since
    \(\costDomThresh\) is a constant independent of \(N\), and \(f\)
    is polynomial-time computable, the total running time is
    polynomial in \(N\).
\end{proof}


\subsubsection{Cost Instance Dependent $\alpha$-Approximation for \uMax} \label{sec:instance_dep_alpha_approx_umax}

\begin{algorithm}[H]
\caption{Approximation Algorithm for ARGF with Additive Costs} \label{alg:argf_approx}
\begin{algorithmic}[1]
\Require Number of agents $N$, value oracle $f$, agents $\bB$, competencies $p_i \in \seT{P}$, costs $c_i \in \seT{C}$.
\State Define $\nu(n) \deF \argmin_{|\bB| = n} \sum_{i \in \bB} c_i$. \Comment{Minimum cost solution for $n$ agents.}
\State Initialize solution $\widehat{\bOPT} \gets \setB$, condition counter $\tT{n}_c \gets 1$.
\For{$n = 1$ to $N$}
    \State $\widehat{\bOPT} \gets \argmax \{ \mu(\widehat{\bOPT}),  \mu(\nu(n)) \}$
    \If{$\swapGainFunc(n) < \minGapC$}
        \State $\tT{n}_c \gets \tT{n}_c + 1$
    \EndIf
\EndFor
\If{$\tT{n}_c = N$}
    \State Solution $\widehat{\bOPT} = \bOPT$.
\EndIf
\State Return $\widehat{\bOPT}$
\end{algorithmic}
\end{algorithm}


\begin{theorem} \label{thm:constant_factor_param_approx}
    For the NP-hard $\mu$-\textsc{Max} problem There exists an $\alpha$-approximation of $\bOPT$, such that, 
    \begin{align}
        \mu(\bOPT) \leq \alpha \, \mu(\widehat{\bOPT}) \quad \text{where,} \quad \alpha \geq \alpha(\Gamma).
    \end{align}
    Where $\alpha$ is a polynomial time function of the a priori parameters of the problem, $\Gamma$, namely the set of costs and competencies $\Gamma \deF (\setC, \seT{P})$.
\end{theorem}

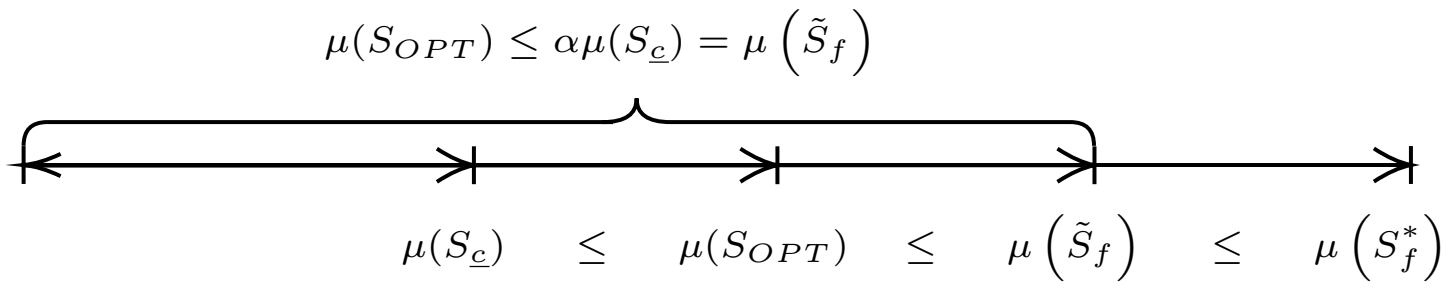
\begin{figure}
    \centering
    \input{diagrams/opt_diagram}
    \caption{\textbf{Gap Amplification Argument:} We illustrate the proof of Theorem \ref{thm:constant_factor_param_approx}. We can construct two candidate solutions via  $\minCostSol$. An upper bound can always be constructed as a $\alpha$ multiple of this gap $\minCostSol$. Given that the function is ultimately upper bounded by $f(\bB^*_f)$, a $\alpha$ factor such that $\mu(\bOPT) \leq \alpha \, \mu(\widehat{\bOPT})$ can always be constructed from the a priori ratio for $f(\bB^*_f)$ to $\minCostSol$. }
    \label{fig:gap_bound_OPT}
\end{figure}

\begin{proof}
    Suppose we use a heuristic to construct a candidate solution to the $\mu$-\textsc{Max} problem. Let us denote the minimum cost solution consisting of $n$ agents as, $\minCostSol$, specifically,
    
    \begin{align}
        \minCostSol \deF  \argmin_{|\bB| = n } \sum_{i=1}^n c_i.
    \end{align}

    These candidate solutions are solvable in polynomial time, as they simply require a sort over $n$ properties (in this case cost, $c_i$). Since $\mu\left(\minCostSol\right) \leq \mu(\bOPT)$, when considering only non-trivial cases where $\mu\left(\minCostSol\right) > 0$,  then,

    
    \begin{align}
        \exists \alpha \in \mathbb{R}^+ \qquad \text{such that} \qquad \mu(\bOPT)  -  \mu\left(\minCostSol\right) \leq \alpha \mu\left(\minCostSol\right).
    \end{align}
    
    To establish the approximation ratio, observe that any optimal solution $\bOPT$ of size $n^*$ 
    satisfies,
    
    \begin{align}
        \mu(\bOPT) &\leq f(\bOPT) - \sum_{i \in \bOPT} c_i \leq \max_{|\bB|=n^*} f(\bB) - \min_{|\bB|=n^*} \sum_{i \in \bB} c_i = f(\tT{Top}_{n^*}(\pB)) - \sum_{\tT{Bottom}_{n^*}(\cB)} c_i,
    \end{align}
    
    where $\tT{Top}_{n^*}(\pB)$ selects the $n^*$ agents with highest competencies, $\pB \subseteq \seT{P}$ , yielding the highest value oracle output for subset size constrained at at size $n^*$, and $\tT{Bottom}_{n^*}(\cB)$ selects the $n^*$ agents with lowest costs. Note that $f(\tT{Top}_{n^*}(\pB)) = f(\bB), \, \forall \bB \in \setB$ and $\min_{|\bB|=n^*} \sum_{i \in \bB} c_i = \sum_{\tT{Bottom}_{n^*}(\cB)} c_i $ by construction. We also know that $\mu(\bOPT) \leq f(\bB_f^*)$ and $f((\bB_f^*))_n) \leq f(\bB_f^*) = \max_{n} f((\bB^*_f)_n)$. The first inequality follows from the definition of $\mu$, the second from maximizing the upper bound componentwise, and the third from the subadditive property 
    (Prop. \ref{prop:argf-subadditivity}) which allows us to decouple profit and cost terms. Therefore, by the gap amplification argument, a bound on $\alpha$ can be constructed as,


    
    \begin{align}
        \alpha \geq  \frac{ \max_{n} f((\bB^*_f)_n)}{\max_{n} \minCostSol } \qquad \text{where} \, (\bB_f^*)_n \deF \argmax_{|\bB| = n } \sum_{i=1}^n p_i. 
    \end{align}
    
     For our candidate solution $\widehat{\bOPT}$ of some size $\hat{n}$, we have,
    
    \begin{align}
        \frac{\mu(\bOPT)}{\mu(\widehat{\bOPT})} 
        &\leq \frac{f(\tT{Top}_{n^*}(\pB)) - \sum_{\tT{Bottom}_{n^*}(\cB)} c_i}
                      {\mu(\widehat{\bOPT})}.
    \end{align}
    
    To get a bound independent of $n^*$, we take the worst case over all possible sizes:
    \begin{align}
        \alpha(\Gamma) =  
            \frac{\max_{n \in \{1,\ldots,N\}} \left\{ f(\tT{Top}_n(\pB)) - \sum_{\tT{Bottom}_n(\cB)} c_i \right\} }
                 {\max_{n \in \{1,\ldots,N\}} \mu(\minCostSol)},
    \end{align}
    
    Given the subadditive property (Prop. \ref{prop:argf-subadditivity}) we need only consider agents with properties $p_i - c_i > 0$, such that there contribution strictly outweighs their cost as a singleton. Note that $\mu(\minCostSol) \geq p_i - c_i > 0$ and $f(\tT{Top}_n(\pB)) - \sum_{\tT{Bottom}_n(\cB)} \geq \max_{i,j \in \setB}  \{ p_i - c_j \} > 0$. This $\alpha(\Gamma)$ is computable in polynomial time since it requires, sorting agents by $p_i$ and $c_i$: $\bigO(N \log N)$. Computing $f(\cdot)$ for different inputs, which by Prop. \ref{prop:argf-oracle} is obtainable in polynomial time. Subsequently taking the maximum over the numerator and denominator. To produce a tighter bound, we leverage the inequality, $\mu(\bB) \leq f(\tT{Top}_n(\pB)) - \sum_{\tT{Bottom}_n(\cB)}c_i, \forall \bB \in \setB$. 

    



    \begin{align}
        \alpha \geq  \frac{ \max_{n} \left\{ f(\tT{Top}_n(\pB)) - \sum\limits_{\tT{Bottom}_n(\cB)}c_i \right\}}{\max_n \left\{  \minCostSol \right\} }. \label{eq:alpha_param_bound}
    \end{align}

    
    Since $f(\tT{Top}_n(\pB))$ and $\minCostSol$ are all computable in polynomial (linear) time, for each solution of fixed size $n$. Our approximation algorithm enumerates all possible team sizes $n \in \{1, \ldots, N\}$, constructs $\minCostSol$ for each $n$, and outputs,
    
    \begin{align}
        \widehat{\bOPT} = \argmax_{n} \mu(\minCostSol).
    \end{align}
    
    Since each $\minCostSol$ is computable in $\bigO(N \log N)$ time via sorting, and we evaluate at most $N$ candidate sizes, the overall algorithm runs in polynomial time. It follows that Eq. \eqref{eq:alpha_param_bound} always holds, providing a constant factor bound $\alpha(\Gamma)$ as a function of parameters $\Gamma = (\setC, \seT{P})$, such that $\mu(\bOPT) \leq \alpha \, \mu(\widehat{\bOPT})$.
    
    
    
\end{proof}

\paragraph{Summary of Hardness for the \uMax:} Notably for the case of the ARGF, despite the competency property (Prop. \ref{prop:argf-competency}) enabling a linear time algorithm to optimise the original value oracle $f(\cdot)$, the introduction of additive costs can transform the native optimisation problem, which was originally tractable, to an optimisation problem that is NP-hard, and outside the class of APX hard in the worst case. Therefore we impose additional structure on the cost-competency structure $(\seT{C}, \seT{P})$. This allows to derive approximations of the \uMax problem or obtain exact solution in polynomial time. Enabling such approximations to the problem allows us to obtain a concrete idea of what is computable within polynomial time constraints - which we use as a meaningful benchmark for any online learning of the \uMax problem which we investigate further in Section \ref{sec:online_learing_umax}.




%% file: diagrams/opt_diagram.tex
\tikzset{every picture/.style={line width=0.75pt}} 

\begin{tikzpicture}[x=0.75pt,y=0.75pt,yscale=-0.85,xscale=0.85, font=\scriptsize]

\draw [color={rgb, 255:red, 0; green, 0; blue, 0 }  ,draw opacity=1 ]   (3.33,63) -- (412.89,63) ;
\draw [shift={(412.89,63)}, rotate = 180] [color={rgb, 255:red, 0; green, 0; blue, 0 }  ,draw opacity=1 ][line width=0.75]    (0,5.59) -- (0,-5.59)(10.93,-4.9) .. controls (6.95,-2.3) and (3.31,-0.67) .. (0,0) .. controls (3.31,0.67) and (6.95,2.3) .. (10.93,4.9)   ;
\draw [shift={(3.33,63)}, rotate = 0] [color={rgb, 255:red, 0; green, 0; blue, 0 }  ,draw opacity=1 ][line width=0.75]    (0,5.59) -- (0,-5.59)(10.93,-3.29) .. controls (6.95,-1.4) and (3.31,-0.3) .. (0,0) .. controls (3.31,0.3) and (6.95,1.4) .. (10.93,3.29)   ;
\draw  [color={rgb, 255:red, 0; green, 0; blue, 0 }  ,draw opacity=1 ] (319.33,57.33) .. controls (319.33,52.66) and (317,50.33) .. (312.33,50.33) -- (194.3,50.33) .. controls (187.63,50.33) and (184.3,48) .. (184.3,43.33) .. controls (184.3,48) and (180.97,50.33) .. (174.3,50.33)(177.3,50.33) -- (10.33,50.33) .. controls (5.66,50.33) and (3.33,52.66) .. (3.33,57.33) ;
\draw    (3.87,63.07) -- (136.27,63.07) ;
\draw [shift={(136.27,63.07)}, rotate = 180] [color={rgb, 255:red, 0; green, 0; blue, 0 }  ][line width=0.75]    (0,5.59) -- (0,-5.59)(10.93,-4.9) .. controls (6.95,-2.3) and (3.31,-0.67) .. (0,0) .. controls (3.31,0.67) and (6.95,2.3) .. (10.93,4.9)   ;
\draw    (3.87,63.07) -- (225.87,63.07) ;
\draw [shift={(225.87,63.07)}, rotate = 180] [color={rgb, 255:red, 0; green, 0; blue, 0 }  ][line width=0.75]    (0,5.59) -- (0,-5.59)(10.93,-4.9) .. controls (6.95,-2.3) and (3.31,-0.67) .. (0,0) .. controls (3.31,0.67) and (6.95,2.3) .. (10.93,4.9)   ;
\draw    (4.27,63.07) -- (319.47,63.07) ;
\draw [shift={(319.47,63.07)}, rotate = 180] [color={rgb, 255:red, 0; green, 0; blue, 0 }  ][line width=0.75]    (0,5.59) -- (0,-5.59)(10.93,-4.9) .. controls (6.95,-2.3) and (3.31,-0.67) .. (0,0) .. controls (3.31,0.67) and (6.95,2.3) .. (10.93,4.9)   ;

\draw (90.33,15.33) node [anchor=north west][inner sep=0.75pt]  [color={rgb, 255:red, 0; green, 0; blue, 0 }  ,opacity=1 ] [align=left] {$\displaystyle \mu ( S_{OPT}) \leq \alpha \mu ( S_{\underline{c}}) =\mu \left(\tilde{S}_{f}\right)$};
\draw (113,75.67) node [anchor=north west][inner sep=0.75pt]  [color={rgb, 255:red, 0; green, 0; blue, 0 }  ,opacity=1 ] [align=left] {$\displaystyle \mu ( S_{\underline{c}}) \ \ \ \  \leq  \ \ \ \ \mu ( S_{OPT}) \ \ \ \leq \ \ \ \ \mu \left(\tilde{S}_{f}\right) \ \ \ \ \leq \ \ \ \ \mu \left( S_{f}^{*}\right)$};

\end{tikzpicture}

%% file: sections/learning.tex
\section{Online Learning for the \uMax Problem} \label{sec:online_learing_umax}

We now relax the complete-information assumption and consider a learning setting in which the learner must solve the \uMax problem and identify an optimal committee through a sequence of interactions with the experts. To formally present our results in this setting, we first introduce the interaction model between the learner and the experts.

\subsection{Online Learning}

We study the a special class of subadditive functions (ARGF) in an online setting where the principal must learn to optimize her net utility (\uMax Problem) through repeated interaction with strategic agents. In contrast to the offline setting where the value oracle $f$ and agent costs $\{c_i\}_{i=1}^N$ are known, we consider the scenario where the principal initially possesses no knowledge of either the stochastic value oracle $f$ or the agents' private valuation costs. The principal's challenge is therefore twofold: she must simultaneously learn the value oracle $f$ through noisy observations of team outcomes, and each agent's hidden cost $c_i$ through their binary participation responses to posted contract offers. This coupled learning problem introduces a natural exploration-exploitation objective where the principal must balance the cost of experimentation against the opportunity cost of deploying suboptimal incentive schemes. We formalize this as a repeated game over $T$ rounds and measure performance via $\alpha$-regret (Definition~\ref{def:regret}), which compares the principal's cumulative utility against an $\alpha$-fraction of the optimal hindsight utility achievable under perfect information. Our main result is an \textit{Explore-Then-Adapt} framework that achieves no-regret guarantees by decoupling cost exploration from value learning, yielding a meta-algorithm whose regret depends on the structure of the \uMax problem.

\begin{definition}[$\alpha$-Regret]\label{def:regret}
For an approximation ratio \(\alpha\ge1\), the expected
\(\alpha\)-regret over \(T\) rounds is
\[
R_T
\deF
T\OPT
-
\alpha\,
\mathbb{E}\!\left[\sum_{t=1}^T \mu( \resp(\aB^t) )\right].
\]
An algorithm is \(\alpha\)-no-regret if \(R_T=o(T)\).
\end{definition}


Where $\resp(\cdot)$ represents the \textit{response function}, the action that the collective of agents takes in response to the principal's action $\aB$. Online learning involves learning the parameters of the value oracle, $f$, in additional to the hidden deterministic cost, $c_i$. In the finite time setting, we aim to minimise regret over discrete rounds, and achieve no-regret behaviour as $T$ approaches infinity.

\paragraph{Cost Uncertainty:} As the internal costs of the incentivisation structure are not known to the principal, we outline a straightforward protocol for the principal's interactions with the agent(s). Let $\aB$ denote the incentivisation price that the the principal offers to the agent(s) to incentivise their actions, indexed by $\aB_i$ representing the amount offered to agent $i$ to incentivize them to act. The response the goes as follows, 

\begin{align}
    \resp_i(\aB) = 
        \begin{cases} 
        1 & \text{if } \aB_i \geq c_i \\
        0 & \text{otherwise}
        \end{cases}
\end{align}

The response of an agent $i$ therefore depends on whether or not offered contract is greater than the internal cost of the agent. Not surprisingly this has parallel to the equilibrium structure of the problem when the agent can freely choose to act (see Appendix \ref{sec:equilibrium_structure}). In the imperfect information setting, the net utility function becomes for the principal $\netUtilFunc(\bB)$ and utility function for the agents $\utlB_i(\aB)$ becomes,

\noindent
\begin{minipage}[t]{0.48\textwidth}
\begin{equation}
  \netUtilFunc(\bB)
  =
  f(\bB) - \langle \aB, \resp(\aB) \rangle,
  \label{eq:net_util_func_uncertainty}
\end{equation}
\end{minipage}
\hfill
\begin{minipage}[t]{0.48\textwidth}
\begin{equation}
  \utlB_i(\aB)
  =
  \aB_i - c_i .
  \label{eq:agent_rewards}
\end{equation}
\end{minipage}

\vspace{3.8mm}

\subsection{Agent Interaction Protocol}

We impose the following assumptions on rationality and economic realism in our system.

\begin{assumption} \label{ass:cost_break_even}
    \textbf{Cost Break Even:} If an agent (follower) can recuperate its cost of participation, then it will participate unless not participating is more profitable.
\end{assumption}


\begin{assumption}
    \textbf{Common Knowledge:} Everyone has a complete history of everyone else's contributions, and actions and estimates uncertainty accordingly.
\end{assumption}

\begin{assumption}
    \textbf{Stochastic Interaction Model:} Each agent \(i\in[N]\) has a fixed unknown cost \(c_i\in[0,1]\).
    At round \(t\), the principal posts payments
    \(\mathbf a_t=(a_{1,t},\ldots,a_{N,t})\), inducing
    \[
    b_{i,t}=\mathbf \indiC \{a_{i,t}\ge c_i\},
    \qquad
    S_t=\{i\in[N]:b_{i,t}=1\}.
    \]
    The principal observes \(S_t\) and a random outcome
    \(Y_t\in[0,1]\) satisfying $\mathbb E[Y_t\mid S_t]=f(S_t)$.
    Conditional on the selected committees, the outcomes are independent
    across rounds, and \(f\) and \(\mathbf \{c_i\} \) are stationary.
\end{assumption}


\subsection{Online Learning and $\mu$-\textsc{Maximisation}} \label{sec:OL_uMax}

In general, the learning algorithm consists of two phases, as the uncertainty of $\mu$ can be viewed as an additive sum of two uncertainties, that is,

\begin{align}
    \bar{\mu}(\bB)
    &=
    \widehat{\mu}(\bB)
    +
    \ucB^{(f)}(\bB)
    +
    \sum_{i \in \bB}\ucB^{(c)}_i
    = \widehat{f}(\bB) - \sum_{i \in \bB} \widehat{c}
    +
    \underbrace{\ucB^{(f)}(\bB)
    +
    \sum_{i \in \bB}\ucB^{(c)}_i}_{\text{UCB Error}}.
\end{align}

where, $\ucB^{(f)}(\bB)$ represents the upper confidence bound (UCB) on the estimate for $f$, which is typically a PAC estimate stochastic function $f$, and  $\ucB^{(c)}_i$ represents an UCB estimate on the agent's internal costs $c_i$, which is a deterministic estimate, subject to the contraction governed by Lemma \ref{lem:DemandLearnBound}. Therefore, we have two modes of learning, $f$ is a stochastic function with unknown parameters, and $c_i$ an internal cost to each agent. 

\begin{definition}\label{def:alpha_verif}
    \textbf{$\alpha$-Verification Function:} An verification function $\verifFunc(\tilde{\setB}, \setH)$ exists such that when given a set of base arms $\tilde{\setB} \subseteq \setB$ and history $\setH$, the verification function is able to discriminate between an $\alpha$-approximate solution, and other solutions within $\tilde{\setB}$,
    \[
        \verifFunc(\tilde{\setB}, \setH) = 1 \implies \mu(\bOPT) \leq \alpha \max_{\tilde{\bB} \in \tilde{\setB}} \mu(\tilde{\bB}) 
    \]
\end{definition}

Def. \ref{def:alpha_verif} provides a means for our function to be guaranteed that given the level of $\alpha$ approximation, there is a sufficiently subset $\tilde{\setB} \in \setB$ such that  $\tilde{\bB}^* \in \tilde{\setB}$, serving as the $\alpha$-approximate solution.

\begin{algorithm}[h!] 
\caption{Explore--Then--Adapt (ETAD)}
\label{alg:argf_explore_then_adapt}
\begin{algorithmic}[1]
\State Initialize $t \gets 1$, $\ell \gets 1$. Initialize history $\setH\gets \emptyset$ 
\While{\textsc{True}} \Comment{\textbf{Phase I.} Sufficient Exploration.}
        \While{$t < 2^\ell$} 
            \State $\setH\gets \setH\cup \OL(\setB, 2^\ell)$ 
            \If {$\verifFunc(\mathcal{H}, \setB)$ = 1} \Comment{The $\alpha$-approximation conditions are verified.}
                \State $\tilde{\setB} \gets \Gamma(r_i)$. \Comment{Construct subset of basis sets (arms) $\tilde{\setB}$.}
                \State \textbf{Break.} Go to Phase II.
            \Else
                \State $\ell \gets \ell + 1$
            \EndIf
        \EndWhile
\EndWhile

\State Perform an online learning algorithm $\OL(\tilde{\setB}, T-2^\ell)$. \Comment{\textbf{Phase II.} Adaptive learning.}

\end{algorithmic}
\end{algorithm}



\paragraph{Explore Then Adapt Paradigm (ETAD):} Learning algorithm adheres to the general approach, governed by two phases. In the fist phase, denoted as \textit{heuristic exploration}, we conduct online learning such that we learn a \textit{sufficient heuristic}, verified by $\verifFunc\{i\}_N)$ over some set of base arms $\{i\}_N$, on the $\mu$-\textsc{Max} problem enabling an $\alpha$-approximation of the $\mu$-\textsc{Max} problem. Once a sufficient heuristic is verified by $\verifFunc\{i\}_N)$, a set of \textit{base trial arms} can be extracted in polynomial time via $\Gamma(\{i\}_N)$, with the only caveat that the cardinality of $\Gamma(\{i\}_N)$ scales polynomially with respect to number of agents $N$. The general specifications of ETAD are presented in Algorithm \ref{alg:argf_explore_then_adapt}. The maximum regret at each time step is w.l.o.g. bounded $\tT{reg}_t \leq \Delta_\mu$. We break down the regret at each time step, $\tT{reg}_t$, in to two components, 

\begin{align}
    \tT{reg}_t &= \mu(\bOPT) - \mu(\bB_t) = \underbrace{f(\bOPT) - f(\bB_t)}_{\text{$\alpha$-gap in $f$.}} - \underbrace{ \left(\sum^{\bOPT} c_i - \sum^{\bB_t}  c_i \right) }_{\text{$\alpha$-gap in $c_i$.}} \leq \Delta_\mu.
\end{align}

In the \textit{exploration} phase we repeatedly play all arms in the ground set, receive response, to learn $f$, simultaneously learning $c_i$, under a semi-bandit feedback setting. Once a sufficient number of samples are drawn our verifier $\verifFunc(\mathcal{H}, \setB)$ verifies that an accurate $\alpha$-approximation can be made with the level of confidence. In the \textit{adapt} phase next, we measure the probability of misspecification, that is, given $T$ samples. For estimation of $f$, suppose some abstract function dictates how many times arm $\tilde{\bB} \in \tilde{\setB}$ was played, and what is the estimation confidence for the estimated $f(\tilde{\bB})$. Naturally, given any online learning algorithm $\OL(\tilde{\setB}, T)$ that operates on $\tilde{\setB}$ arms, with sample size $T$, we impose a polynomial upper bounding function, 


\begin{align}
    \exists k > 0 \quad \text{such that}, \quad \Delta_f(\tilde{\bB}) \deF |f(\tilde{\bB}) - \hat{f}(\tilde{\bB})| \leq C_1\left( \frac{ \log(1/\delta) }{T} \right)^k, \quad \forall \tilde{\bB} \in \tilde{\setB}. \label{eq:competency_estimate_p_shrink}
\end{align}

with probability $1-\delta$. In other words when we draw $T$ samples, our PAC confidence estimate on $f$ increases, closing the uncertainty gap $\Delta_f(\tilde{\bB})$.



\begin{theorem} \label{thm:regret_argf}
    \TXTRegretARGF
\end{theorem}

\begin{proof}

    In the verification phase of the algorithm, the algorithm draws continuous samples receiving feedback for all arms in the basis set $\tilde{\bB} \in \tilde{\setB}$ until a it is verified by $\verifFunc(\setH, \setB)$, on observation history $\setH$ such that an $\alpha$-approximation is valid (see Def. \ref{def:alpha_verif}).  The number of samples required for $\verifFunc(\setH, \setB)=1$ to hold with high probability (failure probability $O(1/T)$) is
    \[
    T_{\verifFunc}
    \;=\;
    \Theta\Bigl(\frac{\log(NT)}{\varepsilon_c^2}\Bigr)
    \]
    (or the analogous quantity under a $k$-power concentration bound).  
    This contributes an additive $O\bigl(N\log(NT)/\varepsilon_c^2\bigr)$ term to the regret.
    
    \sectiondivider
    
    \textbf{Explore then Commit Paradigm:} To show that there exists an online learning algorithm,  consider the explore-then-commit (ETC) framework where the learner draws sufficient amount of samples, denoted as $\Texp$. Let $\oecFailureCost$ represent the maximum loss the principal could achieve when playing suboptimally, specifically, 

    \begin{align}
        \oecFailureCost \deF \argmax_{\tilde{\bB} \in \tilde{\setB}} \mu(\tilde{\bB}).
    \end{align}
    
    Then the regret during the exploration phase is upper bounded by,

    \begin{align}
         R_T^{\tT{explore}} \leq \sum_{t=1}^{\Texp} (\mu(\bOPT) - \alpha \mu(\bB_t)) \leq T_{\tT{exp}} \oecFailureCost.
    \end{align}

    Assuming a sufficiently large sample size such that $T \gg T_{\tT{exp}}$, the regret behaviour of the system is segmented into two components, 
    
    \begin{align}
        \tT{reg}_t &= \mu(\bOPT) - \mu(\bB_t) = \underbrace{f(\bOPT) - f(\bB_t)}_{\Delta_f} - \underbrace{ \left(\sum_{i \in \bOPT} c_i - \sum_{i \in \bB_t}  c_i \right) }_{\text{$\alpha$-gap in $c_i$.}} \leq \Delta_\mu.
    \end{align}

    During the exploration phase, $\Delta_f$ is not necessarily being optimised, however, there exists an algorithm, per analysis from Lem. \ref{lem:DemandLearnBound}, such that the confidence interval, $\epsilon_c \deF \ucB^{(c)}$ is decreasing at a rate of,

    
    \begin{align}
        \epsilon_c \leq \frac{1}{T}.
    \end{align}
    This rate of decrease sustains itself from the interval $t = 1 \to T$. Furthermore, per the estimation bound from Eq. \ref{eq:competency_estimate_p_shrink}, for sub-Gaussian processes, in general for each arm we have a high probability, $1-\delta$, confidence bound, 

    \begin{align}
        \epsilon_f \leq C_1 \left(  \frac{1}{T_f}\right)^k.
    \end{align}

    This wholly depends on the confidence estimation shrinkage of the online learning algorithm $\OL(\tilde{\setB}, T - T_{\tT{exp}})$. 

    \sectiondivider
    
    \paragraph{Case I: $k > 1$.} We analyse scenario where when the error is sufficiently small, then the estimation error produced by cost learning, $\epsilon_c$, could be used to bound the estimation error for learning of the value oracle $\epsilon_f$. We wish to impose the scenario such that with high probability $1 - \delta$, 
    

    \begin{align}
        \frac{1}{T} \geq C_1 \left( \frac{ \log(1/\delta) }{T } \right)^k.
    \end{align}

    For $k > 1$, we have,
    \begin{align}
    \Texp &\geq \bigl( C_1 (\log(1/\delta))^k \bigr)^{\frac{1}{k-1}} . \label{eq:case_1_T_condition}
    \end{align}
    
    Therefore, the inequality holds such that,

    \begin{align}
        \epsilon_f \ll \epsilon_c \implies \epsilon_f + \epsilon_c \leq 2 \epsilon_c 
    \end{align}

    When the condition expressed in Eq. \eqref{eq:case_1_T_condition} is valid, the probability that $\alpha \mu(\tilde{\bB}_\mu^*) \geq \mu(\bOPT)$ occurs with high probability $1-\delta$ for $\tilde{\bB}_\mu^* \in \tilde{\setB}$. Because the solution to a proxy $\hat{\utlA}$ will result in a solution such that $\utlA(\bOPT)  \leq \alpha \utlA(\tilde{\bB}_\mu^*) \pm 2\epsilon_c $,  accordingly the rate of decline for $\epsilon_f$ is far sharper than the rate of decline for $\epsilon_c$. Therefore for sufficiently large $T$ we can say that there exists a finite $\Texp$ such that, $\epsilon_f \leq \epsilon_C$, we solve for $\Texp$ when Eq. \eqref{eq:case_1_T_condition} is fulfilled indicating that the uncertainty on cost $c_i$ will dominate uncertainty $f$.
    
    
    Putting it all together, in a PAC manner, the principal learns with high probability a ranking over all arms in $\tilde{\setB}$, which means that with sufficient confidence, we no longer have misspecfication about the computing $\bOPT$. Therefore, we consider the condition, for $N$ total cost uncertainties,


    \begin{align}
        N \epsilon_c \leq \frac{ \uSpan}{4},
    \end{align}

    where $\epsilon_c = 1/T$. Let $\uSpan \deF \min_{ij} \left( \utlA(\bB_i) - \utlA(\bB_j) \right)$. Suppose and algorithm draws continuous samples $T$, where eventually a \textit{breakage} condition is met, defined as,

\begin{align}
    \frac{4N}{T} \leq  \uSpan, \quad \forall i, j \in \tilde{\setB}.,\label{eq:argf_sample_stopping_condition}
\end{align}

which represents the smallest gap between any two possible subsets $\bB_i$ and $\bB_j$. Therefore, the sufficient sample size $\Texp$ is,

    \begin{align}
        \Texp \geq \frac{4N}{ \uSpan}.
    \end{align}

    In the case where, $\epsilon_f \ll  \epsilon_c \leq \uSpan/(4N)$, and $T_{\verifFunc}$ represent the amount of samples required to verify a basis set $\tilde{\setB} \subseteq \setB$.  We can characterize optimal subset learning regret as,

    \begin{align}
        R_T &=  \left(T_{\verifFunc} + \Texp  + \underbrace{\delta (T - \Texp) }_{\text{Failure Cost}} \right) \bar{\Delta} \\
        &\leq C_1 + \left( \underbrace{  \bigl(C_2\,2^k(\log(1/\delta))^k\bigr)^{1/(k-1)}  }_{\text{Exploration Cost}} + \underbrace{\delta T}_{\text{Failure Cost}} \right)\bar{\Delta}
    \end{align}

    when we consider the regret with respect to the $\alpha$-approximation. We need to now find a suitable upper bound on both the cost of failure and exploration cost (i.e. a bound on the cost of taking any subpotimal action). The exploration cost represents the number expected suboptimal plays, we select $\delta = 1/T$. In doing so,
    
    \begin{align}
        R_T &\leq C_1 + \left( C_2^{1/{k-1}} (2^k \log(4T))^{k/(k-1)} + 1  \right) \oecFailureCost.
    \end{align}

    For $k > 1$, constants are absorbed, and the expression becomes,

    \begin{align}
        R_T &\leq C_1 +\left( C_2 \log(T))^{k/(k-1)} + 1  \right) \oecFailureCost \in \bigO \left( \log(T)^{k/(k-1)} \right)
    \end{align}

    

\paragraph{Case II: $k \leq 1$:} We can apply the original analysis with the inequalities, 
    
    \begin{align}
         \epsilon_c < \epsilon_f \implies \epsilon_c + \epsilon_f \leq 2\epsilon_f  .
    \end{align}
    
    For \(0<k<1\), the reverse inequality, 
    \[
    \frac{1}{T} \le C_1\Bigl(\frac{2L}{T}\Bigr)^k
    \]
    holds for all sufficiently large \(T\). Indeed, since \(k-1<0\), we have
    \[
    T^{k-1}=\frac{1}{T^{1-k}}\to 0 \quad \text{as } T\to\infty,
    \]
    so \(T^{k-1}\le C_1 2^k L^k\) for all,
    \[
    \Texp \ge \bigl(C_1 2^k \log(1/\delta)^k\bigr)^{-1/(1-k)}.
    \]
    
    When the inequality is fulfilled the uncertainty on $f$ will dominate uncertainty of cost $c_i$, $2 \epsilon_c \leq 2\epsilon_f$. In the setting $2 \epsilon_c \leq 2\epsilon_f \leq \uSpan$, then when,

\begin{align}
    \Texp \ge \bigl(C_1 2^k \log(1/\delta)^k\bigr)^{-1/(1-k)}
\end{align}

And the regret is bounded by, 

\begin{align}
    R_T &\leq T_{\verifFunc} + \left( \bigl(C_1 2^k \log(1/\delta)^k\bigr)^{-1/(1-k)}  + \delta T\right)\bar{\Delta} +  \sum_{t=\Texp+1}^T \reG_{\OL}(t) \\
    &= C_1 +  \left( \bigl(C_2 2^k \log(1/\delta)^k\bigr)^{-1/(1-k)}  + \delta T\right)\bar{\Delta} +  \underbrace{ \left( \sum_{t=\Texp+1}^T \proB(\epsilon_f > \uSpan) + \delta T  \right)\oecFailureCost}_{\text{Worst case Regret of $\OL$. }}
\end{align}

Given, with probability $1 - \delta$,
\[
\mathbb{P}(\epsilon_f > \uSpan) \leq C_1 \left( \frac{\log(1/\delta)}{T} \right)^k.
\]








The term $\left(\bigl(C_2 2^k \log(T)^k\bigr)^{-1/(1-k)} + 1\right) \oecFailureCost$ converges to a fixed value as $T \to \infty$, therefore, the term remains,

\begin{align}
    R_T &\leq C_3 +  \left( \sum_{t=\Texp+1}^T C_1 \left( \frac{ \log(1/\delta) }{T } \right)^k +\delta T \right)\oecFailureCost
\end{align}

Selecting $\delta = 1/T$,

\begin{align}
    R_T &\leq C_3 +  \left(\sum_{t=\Texp+1}^T C_1 \left( \frac{ \log(T) }{T } \right)^k + 1 \right)\oecFailureCost 
\end{align}

Absorbing constants we obtain,

\begin{align}
    R_T &\leq C_4 +  C_1  \sum_{t=\Texp+1}^T \left(\frac{ \log(T) }{T } \right)^k 
\end{align}

Since the summand is independent of $t$, we have
\begin{align}
R_T
&\leq
C_4
+
C_1
\sum_{t=T_{\exp}+1}^{T}
\left(\frac{\log T}{T}\right)^k 
=
C_4
+
C_1
\left(T-T_{\exp}\right)
\frac{(\log T)^k}{T^k} \\
&=
C_4
+
C_1
\left(1-\frac{T_{\exp}}{T}\right)
T^{1-k}(\log T)^k .
\end{align}
In particular, since $T_{\exp}\geq 0$, it follows that
\begin{align}
R_T
&\leq
C_4
+
C_1
T^{1-k}(\log T)^k .
\end{align}
For $0<k<1$, the function $T^{1-k}(\log T)^k$ diverges as
$T\to\infty$, and hence the additive constant $C_5$ is asymptotically
negligible. Therefore,
\begin{align}
R_T
&\in
\bigO\!\left(
T^{1-k}(\log T)^k
\right).
\end{align}
Moreover, if $T_{\exp}=o(T)$, then,
\begin{align}
R_T
&\leq
C_4
+
C_1
\left(1-o(1)\right)
T^{1-k}(\log T)^k ,
\end{align}
so the leading-order upper bound is,
\begin{align}
R_T
=
\bigO\!\left(
T^{1-k}(\log T)^k
\right).
\end{align}






    
\end{proof}

\paragraph{Remark:} It is important to note that while undergoing $T_{\verifFunc}$, $\Texp$ could also be underway and not be mutually exclusive. For example if during $T_{\verifFunc}$ all arms are played in a semi-bandit feedback setting, the two time periods can overlap in terms of all arms in the ground set being played. Under the condition that $T_{\verifFunc} \leq \Texp$, no additional fixed verification cost would be incurred (i.e. $T_{\verifFunc}=0$). In the conservative case, which we consider in the proof, $T_{\verifFunc}$ and $\Texp$ are run separately. Furthermore naturally, for sub-Gaussian functions, where $k = 1/2$, the regret becomes $R_T \in \bigO(\sqrt{T\log T} )$.

\subsection{Cost Valuation Learning Algorithm} \label{sec:valuation_learn}


We illustrate the valuation learning algorithm from \cite{kleinberg:2003_demand_learning}. We treat learning of each agents' internal costs $c_i$ as a \textit{valuation learning problem with identical buyers}, which can be addressed via an iterative algorithm that divides the feasible search space into segments, and gradually shrinks the search space incrementally via a factor of $\varepsilon^2$.

\begin{algorithm}[h!]
\caption{Cost Valuation Learning with Algorithm adapted from \cite{kleinberg:2003_demand_learning}} \label{alg:valuation_learn}
\begin{algorithmic}[1]
\State Initialize lower and upper bounds $\lcB \gets 0$, $\ucB \gets 1$; precision $\varepsilon \gets 1/2$; time $t \gets 1$.
\State Set trial estimated cost $x \gets \ucB$.
\While{$\ucB-\lcB > 1/T$ and $t \leq T$}
    \While{$x \geq \lcB$}
        \State Post offer price $a_i \gets x$ to agent $i$.
        \If{agent $i$ accepts}
            \State  $\ucB \gets x$; $x \gets x - \varepsilon$. 
        \Else
            \State $\lcB \gets x + \varepsilon$ \Comment{Cost valuation is above $x$.}
            \State Refine precision $\varepsilon \gets \varepsilon^2$; \textbf{Break}.
        \EndIf
        \State $t \gets t+1$
    \EndWhile
    \State $\hat{c}_i \gets \ucB$.
\EndWhile
\end{algorithmic}
\end{algorithm}

\begin{lemma} \label{lem:DemandLearnBound}
    \TXTDemandLearnBound{(Proof provided in Appendix \ref{prf:DemandLearnBound}.)}
\end{lemma}

\paragraph{Learning with Modular Value Oracles $f$:} In the setting of learning, we can assume both the value oracle $f$ and costs $c_i$ to be parameters which need to be learned. In this setting suppose the cost (internal valuation) of each agent $c_i$ is deterministic but not revealed to the principal. To begin, consider the cost unconstrained problem, where the objective is to optimize Eq. \ref{eq:netUtilFunc}, where the value oracle $f$ is modular (additive).

\begin{lemma} \label{lem:red_val_learn_additive}
    \TXTReducValLearnAdditiveValueOracle{(Proof provided in Appendix \ref{prf:red_val_learn_additive})}
\end{lemma}

\noindent \textbf{Sketch of Proof:} The key idea is that in the unconstrained knapsack scenario any contribution such that $\expeC[f_i] > c_i$ should be included in the subset. We then need to determine in which cases that is the case, we learn via UCB until we achieve sufficient certainty over that  $\expeC[f_i] > c_i$ in which case they are retained to be incentivized, $i > 0$, or $\expeC[f_i] \leq c_i$, in which case they are eliminated $i = 0$. The sample size is in the order of $\Theta(\log(T))$. Once this is achieved, the only price is the cost of incentivisation, where we can use the algorithm from \cite{kleinberg:2003_demand_learning} to achieve a regret of $ \bigO ( N \log \log T)$. The key idea is to use the algorithm from \cite{kleinberg:2003_demand_learning} which will yield $\bigO ( \log \log T)$ regret for each agent in terms of learning their costs $c_i$. If we consider all agents in the subset to be optimal then the regret would simply be additively $\bigO (N \log \log T)$.

\subsection{UCB Learning for the \uMax Problem} 

\begin{algorithm}[h!] 
\caption{Explore--Then--Adapt for ARGF for UCB}
\label{alg:argf_explore_then_adapt_UCB}
\begin{algorithmic}[1]
\State Initialize $\ell \gets 1$

\While{\textsc{True}} \Comment{\textbf{Phase I.} Cost Exploration.}
        \While{$m^{(c)} < 2^\ell$}
            \For{$i \in 1 \dots N$}
                \State Incentivise agent $i$ with $a_i$ via \textit{cost valuation learning} of Alg. \ref{alg:valuation_learn} 

            \EndFor            
        \EndWhile
        \State Construct confidence intervals for costs, for all $c_i$,
        $
            \left[
                \lcB_{i}^{(c)}, \ucB_{i}^{(c)}
            \right].
        $
        \If {$\forall i \neq j,\; \ucB^{(c)}_i < \lcB^{(c)}_j \;\lor\; \ucB^{(c)}_j < \lcB^{(c)}_i$} \Comment{The intervals are non-overlapping.}
            \State $\tilde{\setB} \gets \left\{ \argmin_{\substack{|\bB| = n}} \sum_{i \in \bB} \hat{c}_i \right\}_{n=1}^{N}$. \Comment{Construct base set of arms.}
            
            \State \textbf{Break.} Go to Phase II.
        \Else
            \State $\ell \gets \ell + 1$
        \EndIf
\EndWhile

\State Online learning via the UCB algorithm, $\OL_{\tT{UCB}}(\tilde{\setB}, T-2^\ell)$. \Comment{\textbf{Phase II.} Adaptive learning.}

\end{algorithmic}
\end{algorithm}

In Alg. \ref{alg:argf_explore_then_adapt}, we proposed a meta-algorithm that is agnostic to the underlying online learning algorithm ($\OL$). Moving forward, we construct a concrete example for $\OL$ and $\verifFunc$ to provide theoretical guarantees on regret. For the verification condition, we specify, cost breakage a verifiable condition defined in Def. \ref{def:cost_breakage_condition}.

\begin{definition} \label{def:cost_breakage_condition}
    \textbf{Cost Breakage:} We define a verification condition as the condition where there exists certainty such that,
    \begin{align} \label{eq:price_learn_verif}
        \ucB^{(c)}_i - \lcB^{(c)}_i \leq \min_{i, j \in \setB}|c_i - c_j|, \quad \forall i \in \setB.
    \end{align}

    In other words a complete rank over $\setC$ can be obtained over the costs, $c_i$ for all $i \in \setB$.
\end{definition}

Where $\ucB^{(c)}_i$ and $\lcB^{(c)}_i$ and the upper and lower confidence bounds for linear costs $c_i$. We apply cost valuation learning algorithm from Alg. \ref{alg:valuation_learn} to estimate these costs via repeated play. Specifically, we define our $\alpha$-verification function, $\verifFunc(\setH, \setB)$, as a verification function sucht that a sufficient number of samples have been drawn to ensure that the \textit{cost breakage} condition (Def. \ref{def:cost_breakage_condition}) is sufficiently met. The sample size for this therefore must be drawn sufficiently such that,

\begin{align}
     \ucB^{(c)}_i - \lcB^{(c)}_i \leq \frac{2}{T_i} \leq \min_{i, j \in \setB}|c_i - c_j|
\end{align}

\paragraph{Cost Verification $\verifFunc$:} Once the sufficient condition is obtained, a full certain ordering over cost can be obtained, $c_1 < c_2 < c_3 ... < c_N$. We use this heuristic to generate $N$ members of a basis set $\tilde{B}$, based on a minimum cost method. Where $\minCostSol$ denotes the minimum cost solution with $n$ agents (see Sec. \ref{sec:instance_dep_alpha_approx_umax}). Thus $\{\minCostSol\}_{n=1 \to N}$ constitutes our basis set $\tilde{\setB}$.

\paragraph{UCB Adaptive Learning on $\tilde{\setB}$:} In the adaptive learning phase we adopt an upper-confidence bound (UCB) learning algorithm \cite{Auer:2002_UCB, Agrawal:1995_UCB, lattimore:2020_bandit_book} on the basis set $\tilde{\setB}$ constituting a PAC estimation over each arm. Let $\uSpan \deF \min_{ij} \left( \utlA(\bB_i) - \utlA(\bB_j) \right)$, then in accordance with standard UCB theory, the regret is logarithmic with respect to $T$ and inversely proportional to gap $\uSpan$.

\begin{theorem} \label{thm:regret_argf_ucb}
    \TXTRegretARGFUCB
\end{theorem}

\begin{proof}
    
 We perform the learning in 3 phases, as demonstrated in Theorem \ref{thm:regret_argf}, the algorithm is subject first to a verification phase, in this phase a sufficient amount of samples is drawn such that the cost breakage condition in Def. \ref{def:cost_breakage_condition} is met. 
 
\paragraph{Verification of the Basis Set $\tilde{\setB}$:} There is a sufficient gap size associated with this condition. Where,

    \begin{align} 
        \frac{2}{T_{\verifFunc}} \leq \min_{i, j \in \setB}|c_i - c_j|, \quad \forall i \in \setB.
    \end{align}

During this phase a constant $T_{\verifFunc}$ number of samples are must be drawn invariant of $T$, assuming $T$ is sufficiently larget such that $T_{\verifFunc} \ll T$. Once this condition is met, we proceed to the adaptation phase, where we impose some online learning algorithm $\OL$ in on our verified basis set $\tilde{\setB}$. The result of the verifier is such that there exists some solution $\tilde{\bB} \in \tilde{\setB}$ such that, $\alpha \mu(\tilde{\bB}) \geq \mu(\bOPT)$ Therefore select a learning algorithm $\OL$ such that,

\begin{align}
    \widehat{\bOPT} = \argmax_{\tilde{\bB} \in \tilde{\setB}} \mu(\tilde{\bB}),
\end{align}

would imply that $\widehat{\bOPT}$ is sufficient for $\alpha \mu(\tilde{\bB}) \geq \mu(\bOPT)$. From Lem. \ref{lem:DemandLearnBound} we know that our uncertainty on $c_i \pm \epsilon_c$ is decreasing at a rate $\epsilon_c \in \bigO(1/T)$. Therefore the combined uncertainty between estimation on $f$ and estimation on $c_i$, denoted as as $\epsilon_c + \epsilon_f$, such that,

\begin{align}
    \alpha \hat{\utlA}(\widehat{\bOPT}) + (\epsilon_c + \epsilon_f)  \geq \utlA(\bOPT).
\end{align}

We can see that the total uncertainty can be represented as a summation between the two uncertainties with respect to the $\alpha$-approximation.

\paragraph{UCB Learning on the Basis Set $\tilde{\setB}$:} Next, we must show that the rate of decline for $\epsilon_f$ is far sharper than the rate of decline for $\epsilon_c$, therefore for large $T$ we can say that there exists a sufficiently large $\Texp$ such that, $\epsilon_c \ll \epsilon_f$, we solve for $\Texp$ when, 


\begin{align}
    \mu(\tilde{\bB})
    &=
    \widehat{\mu}(\tilde{\bB})
    +
    \underbrace{\ucB_{\tilde{S}}^{(f)}(t)
    +
    \ucB_{\tilde{S}}^{(c)}(t)}_{\text{UCB Error}},
    &
    \ucB_{\tilde{S}}^{(f)}(t)
    &\deF
    \sqrt{\frac{2\log t}{t_{\tilde{\bB}}}}.
\end{align}

There $t_{\tilde{\bB}}$ represents the number of times arm $\tilde{\bB}$ was played. Then, for $t > 1$, the inequality holds such that for $t$ total samples,

\begin{align}
    \ucB_{\tilde{S}}^{(f)}(t) \deF \sqrt{\frac{2 \log t}{t_i}} \geq \sqrt{\frac{2 \log t}{t}} \geq \frac{1}{t} \deF \ucB_{\tilde{S}}^{(c)}(t)
\end{align}

Since $\ucB_{\tilde{S}}^{(c)}(t) \leq \ucB_{\tilde{S}}^{(f)}(t), \, \forall \tilde{S} \in \tilde{\setB}$, therefore $\exists \kappa \in [0,1]$ such that,

\begin{align}
    \mu(\tilde{\bB})
    \leq
    \widehat{\mu}(\tilde{\bB})
    +
    (1+\kappa)\ucB_i(t).
\end{align}




For any suboptimal arm $\tilde{\bB} \in \tilde{\setB}$ with gap,
\begin{align}
    \Delta_{\tilde{\bB}}
    \deF
    \mu(\bOPT) - \mu(\tilde{\bB})
    >
    0.
\end{align}
As in the standard UCB, if arm $\tilde{\bB}$ is selected after it has already been sampled many times, then either a concentration event fails, or the confidence width is still large enough to make the suboptimal arm competitive. More precisely, selection of arm $\tilde{\bB}$ can only occur if one of the following events holds,
\begin{align}
    \widehat{\mu}_{\bOPT}(t)
    &\leq
    \mu(\bOPT) - \ucB_{\bOPT}(t),
    \\
    \widehat{\mu}_{\tilde{\bB}}(t)
    &\geq
    \mu(\tilde{\bB}) + \ucB_{\tilde{\bB}}(t),
    \\
    \mu(\tilde{\bB}) + 2(1+\kappa)\ucB_{\tilde{\bB}}(t)
    &\geq
    \mu(\bOPT) .
\end{align}
The first two events are controlled by Hoeffding's inequality. The third event is impossible whenever
\begin{align}
    2(1+\kappa)\ucB_{\tilde{\bB}}(t)
    \leq
    \Delta_{\tilde{\bB}} .
\end{align}
Since $t \leq T$, it is sufficient that
\begin{align}
    2(1+\kappa)
    \sqrt{\frac{2\log T}{N_{\tilde{\bB}}(t)}}
    \leq
    \Delta_{\tilde{\bB}} .
\end{align}
Equivalently, it is enough that
\begin{align}
    N_{\tilde{\bB}}(t)
    \geq
    \frac{8(1+\kappa)^2\log T}{\Delta_{\tilde{\bB}}^2}.
\end{align}
Therefore, defining
\begin{align}
    m_{\tilde{S}}
    \deF
    \left\lceil
    \frac{8(1+\kappa)^2\log T}{\Delta_{\tilde{\bB}}^2}
    \right\rceil ,
\end{align}
the standard UCB argument gives
\begin{align}
    \mathbb{E}[N_{\tilde{\bB}}(T)]
    \leq
    m_{\tilde{S}}
    +
    \sum_{t=1}^{T} 2t^{-3}.
\end{align}
Using $\sum_{t=1}^{\infty} t^{-3} \leq \pi^2/6$, we obtain
\begin{align}
    \mathbb{E}[N_{\tilde{\bB}}(T)]
    \leq
    \frac{8(1+\kappa)^2\log T}{\Delta_{\tilde{\bB}}^2}
    +
    1
    +
    \frac{\pi^2}{3}.
\end{align}
Hence the regret satisfies
\begin{align}
    R_T
    &=
    \sum_{\tilde{\bB}:\Delta_{\tilde{\bB}}>0}
    \Delta_{\tilde{\bB}} \mathbb{E}[N_{\tilde{\bB}}(T)]
    \leq
    \sum_{\tilde{\bB}:\Delta_{\tilde{\bB}}>0}
    \left(
    \frac{8(1+\kappa)^2\log T}{\Delta_{\tilde{\bB}}}
    +
    \Delta_{\tilde{\bB}}
    \left(
    1+\frac{\pi^2}{3}
    \right)
    \right).
\end{align}
In particular, since $\kappa \leq 1$, we have $(1+\kappa)^2 \leq 4$, and therefore
\begin{align}
    R_T
    \leq
    \sum_{\tilde{\bB}:\Delta_{\tilde{\bB}}>0}
    \left(
    \frac{32\log T}{\Delta_{\tilde{\bB}}}
    +
    \Delta_{\tilde{\bB}}
    \left(
    1+\frac{\pi^2}{3}
    \right)
    \right).
\end{align}
Thus the perturbed UCB algorithm preserves the logarithmic regret rate:
\begin{align}
    R_T
    \in
    \bigO
    \left(
    \sum_{\tilde{\bB}:\Delta_{\tilde{\bB}}>0}
    \frac{\log T}{\Delta_{\tilde{\bB}}}
    \right).
\end{align}

\end{proof}

%% file: sections/conclusion.tex
\section{Conclusion}

This paper introduced the class of Augmented Rank-Ordered Gain Functions (ARGF), a framework for modelling collective systems where agent competency proportionally influences aggregate performance under subadditive value oracles. We established that the net utility maximization problem  under ARGF valuations (\uMax) is NP-hard lying outside the APX class (Thm. \ref{thm:uMaxNPHardAPX}) and is inapproximable within $n^{1-\delta}$ factors unless $P=NP$. Despite this worst-case intractability, we identified practically meaningful structural conditions, such as bounded costs and discrete cost gaps (Assumptions \ref{ass:lower_bound_on_costs}-\ref{def:discrete_continuum_costs}), under which the problem admits polynomial-time solutions (Lem.~\ref{lem:polyMajVote}). We further developed an instance-dependent $\alpha$-approximation algorithm (Thm.~\ref{thm:constant_factor_param_approx}) that leverages a priori parameter knowledge to achieve constant-factor $\alpha$-guarantees with polynomial runtime. 

Thereafter, we moved to the online learning setting, where we proposed an Explore-Then-Adapt (ETAD) meta-algorithm (Algorithm \ref{alg:argf_explore_then_adapt}) that decouples cost learning from value oracle estimation, achieving poly-logarithmic regret under verifiable $\alpha$-approximation and general assumptions for online learning. We demonstrate that we can achieve logarithmic regret under the integration of a standard UCB algorithm (Thm. \ref{thm:regret_argf_ucb}). 

\paragraph{Future Directions:} Several promising directions emerged from our analysis that warrant further investigation,

\begin{itemize}
    \item \textbf{Structural Characterization of ARGF:} While we established the ARGF class as a tractable middle ground between submodular and subadditive functions (Fig.~\ref{fig:subadditive_classification}), the full characterization of its containment and separation properties relative to XOS and coverage functions remains incomplete. A deeper structural taxonomy could unlock better approximation algorithms.
    
    \item \textbf{Adversarial Agent Behaviour:} Our learning framework assumed a clean separation between cost exploration and competency learning (Sec.~\ref{sec:OL_uMax}). Extending the analysis to settings with adversarial agents who strategically deviate from myopic responses would yield more robust mechanisms.

    \item \textbf{Equilibrium Structure for the \uMax Problem:} In the current work, we investigate the scenario where agent participation is revealed to the principal. However, in situations where agent participation is private and the reward contract is fixed the equilibrium solution for incentivisation could be considered. A future avenue could be to combine this with the no-regret learning properties of the problem. 
    
    
    

    \item \textbf{Relation of the \uMax Problem as a Dual:} It would be interesting to investigate where the proposed optimisation problem in this paper shares a solution space, unique or otherwise, with any other open problems in combinatorics. A canonical open problem is the optimal weighted majority voting rule, where agents with known independent competences vote over multiple alternatives and the goal is to derive an optimal weight vector that maximizes aggregate accuracy. Demonstrating a duality between the \uMax and such a problem, in terms of costs and competencies, could lead to structural insight.
    
    \item \textbf{Richer Action Spaces:} Extending the agent's action space beyond binary participation to multi-level effort choices (e.g., varying compute budgets or data contributions) would generalize the model to richer incentive structures with continuous actions.
\end{itemize}

From a practical perspective, our framework bridges the gap between the theoretical hardness of subadditive optimization and the practical realities of incentive design in multi-agent systems, providing both algorithmic tools and economic insights for platforms ranging from crowdsourcing and federated learning to LLM routing and sensor fusion networks.







%% file: sections/appendix.tex
\appendix
\onecolumn

\section{Proofs for Complexity and Computational Theory}


\subsection{Hardness of \uMax Problem} \label{sec:hardness_umax}

\begin{theorem} \label{thm:np_hard_argf}
    \textbf{NP-Hardness of the \uMax Problem:} Computing any optimal maximising solution to a net utility maximization problem for ARGF value oracle $f \deF \aRGF$ is NP-hard in the worst case. 
\end{theorem}


\begin{proof}

    We demonstrate a reduction of ARGF with additive costs to the \textsc{Knapsack} problem \cite{karp:1972reducibility}. 
    
    \paragraph{Construction of $f$:}  We construct an instance $f$, that is ARGF (satisfying Prop. \ref{prop:argf-competency} to \ref{prop:argf-subadditivity}), which operates on a finite ground set $\setB = \{1,\dots, N\}$, a set function $f : 2^\setB \to [0,1]$. Specifically, we define $f$ as,
    
    
    
    \begin{align}    
        f(S) = \min\left\{ \sum_{i \in S} w_i,\; \beta \right\}, \qquad c_i = \alpha\, w_i.
    \end{align}

    $f(S)$ is governed by parameters $\alpha \in (0,1)$ and $\beta > 0$. For example we can set $\beta = 1$ and $\alpha = 1/2$. Nevertheless any $\beta > 0$, $\alpha \in (0,1)$ suffices. To specify parameters for $f$, for each $i$, set $w_i = a_i / T$, where $a_i \in \mathbb{R}^+$. 
    
    \paragraph{Verification of ARGF Properties:} To satisfy competency, Prop. \ref{prop:argf-competency}, with respect to competencies we select an assignment such that $w_i \geq w_j \Leftrightarrow  p_i \geq p_j$, trivially this can be done by setting $p_i = w_i/\sum_{i \in \setB} w_i$. To establish boundedness, Prop. \ref{prop:argf-boundedness}, we set $w_i > 0$ and $\sum_{i=1}^n w_i = 1$, which bounds $f(S) \in [0, 1]$ for all $S \in 2^\setB$. With respect to the oracle property, Prop. \ref{prop:argf-oracle}, the summation of weights $w_i$ can be computed in polynomial time. To satisfy the empty set property, Prop. \ref{prop:argf-anchoring}, we define $f(\emptyset) = 0$. To satisfy subadditivity, Prop. \ref{prop:argf-subadditivity}, let $A,B \subseteq N$ and denote $x_A = \sum_{i \in A} w_i$, $x_B = \sum_{i \in B} w_i$. Then,
    
    \begin{align}
        f(A \cup B) \leq \min(x_A + x_B,\, \beta) \le \min(x_A,\,\beta) + \min(x_B,\,\beta) = f(A) + f(B),
    \end{align}
    
    since if both $x_A,x_B < \beta$ the inequality holds with equality, and if at least one is $\ge \beta$ the right‑hand side is at least $\beta$ while the left is at most $\beta$.


    \paragraph{Construction of $f$ with Costs:} 
    We introduce non‑negative costs $c_i \in \mathbb{R}_{\ge 0}$ for each $i \in N$. Originally for $f$, ARGF structure informs us that $\bB_f^*$ can be solved in a greedy method by simply via the competency property (Prop. \ref{prop:argf-competency}), however, the introduction of any additive cost, such that $c_i < \max_{\bB \in \powSetB}( f(i \cup \bB) - f(\bB))$, results in the lack of correspondence of competencies, $p_i$, to reflect the optimal solution structure from $f$. In the general case, solving $\argmax_{S\in \powSetB}\mu(S)$ cannot be done optimally in a greedy manner as opposed to $\argmax_{S \in \powSetB}f(S)$ under arbitrary cost.
    
    
    
    
    \paragraph{Knapsack Problem:}
    In the canonical NP-complete \textsc{Knapsack} problem \cite{karp:1972reducibility}, states that given positive integers $w_1, \dots, w_N$ and a target number $T$, decide whether there exists $S \subseteq \setB$ such that,
    
    \[
    \sum_{i \in S} w_i = T.
    \]
    
    \paragraph{$\mu$-Maximization Problem:} For any $S \subseteq \setB$, let $x = \sum_{i \in S} w_i$, therefore it holds that $\sum_{i \in S} c_i = \alpha x$. Then,
    \begin{align}
    \mu(S) = \min(x, \beta) - \alpha x
          = \begin{cases}
            (1-\alpha)x, & x \le \beta,\\[4pt]
            \beta - \alpha x, & x > \beta.
            \end{cases}
    \end{align}
    The function is strictly increasing on $[0,\beta]$ (slope $1-\alpha > 0$) and strictly decreasing on $(\beta,\infty)$ (slope $-\alpha < 0$). Hence the unique global maximum is attained at $x = \beta$, yielding value $(1-\alpha)\beta$. Thus an solution for \textsc{Max-$\mu$} is a solution to the \textsc{Knapsack} problem $x = \beta$. Since \textsc{Knapsack} is NP‑complete, \textsc{Max-$\mu$} is NP‑hard. 
    
    \hfill $\Box$
    
    

\sectiondivider

\paragraph{Alternative Proof via Reduction from \textsc{Subset Sum}:} We present an alternative proof of NP-hardness via the reduction from \textsc{Subset Sum} \cite{karp:1972reducibility}. An instance of \textsc{Subset Sum} consists of positive integers $w_1,\dots,w_n$ and a target value $\beta \in \mathbb{Z}_{>0}$. The question is whether there exists a subset $S \subseteq \{1,\dots,n\}$ such that,

\[
    \sum_{i\in S} w_i = \beta .
\]

We now show that the constructed \textsc{Max-$\mu$} instance has a solution
$S$ with
\[
    \mu(S) \ge (1-\alpha)\beta
\]
if and only if the original \textsc{Subset Sum} instance has a subset
$S$ with
\[
    \sum_{i\in S} w_i = \beta .
\]

First, suppose there exists a subset $S$ such that
$\sum_{i\in S} w_i = \beta$. Then $x(S)=\beta$, and therefore
\[
    \mu(S)
    =
    \min\{\beta,\beta\} - \alpha\beta
    =
    (1-\alpha)\beta .
\]
Thus the \textsc{Max-$\mu$} instance admits a solution of value at least
$(1-\alpha)\beta$. Conversely, suppose there exists a subset $S$ such that,

\[
    \mu(S) \ge (1-\alpha)\beta .
\]
If $x(S)\le \beta$, then
\[
    \mu(S) = (1-\alpha)x(S).
\]
Since $1-\alpha>0$, the inequality
\[
    (1-\alpha)x(S) \ge (1-\alpha)\beta
\]
implies $x(S)\ge \beta$. Together with $x(S)\le \beta$, this gives
$x(S)=\beta$. If instead $x(S)>\beta$, then,

\[
    \mu(S)
    =
    \beta-\alpha x(S)
    <
    \beta-\alpha\beta
    =
    (1-\alpha)\beta,
\]
which contradicts $\mu(S)\ge (1-\alpha)\beta$. Hence this case is impossible.
Therefore, any subset attaining value at least $(1-\alpha)\beta$ must satisfy
$x(S)=\beta$, i.e.,
\[
    \sum_{i\in S} w_i = \beta .
\]

Thus, deciding whether the constructed \textsc{Max-$\mu$} instance has asolution of value at least $(1-\alpha)\beta$ is equivalent to deciding whether the original \textsc{Subset Sum} instance has a subset summing exactly to $\beta$. Since \textsc{Subset Sum} is NP-complete, the decision version of \textsc{Max-$\mu$} is NP-hard. Consequently, the optimization version of \textsc{Max-$\mu$} is also likewise NP-hard.

\end{proof}

\section{Structural Properties of the \uMax Problem}

\subsection{Technical Lemma: Segment-wise Dominance}

\begin{lemma}\label{lem:seg_dominance}
\textbf{Segment-wise Dominance:} Let \(N \in \mathbb{N}\), and let $\{a_i\}_{i=1}^N, \{b_i\}_{i=1}^N \subset \mathbb{R}_{\ge 0}$ satisfy
$\sum_{i=1}^N a_i = A, \, \sum_{i=1}^N b_i = B$,
with \(A > B\). 
\end{lemma}

\begin{proof}
Suppose, for contradiction, that \(a_i \le b_i\) for all \(i \in \{1,\dots,N\}\). Summing over \(i\) yields,
\[
\sum_{i=1}^N a_i \le \sum_{i=1}^N b_i,
\]
that is, \(A \le B\), contradicting \(A > B\). Equivalently, by the pigeonhole principle (\textit{Schubfachprinzip}), the inequality \(A/N > B/N\) implies that not all segments can satisfy \(a_i \le b_i\); hence there must exist at least one index \(i\) such that \(a_i > b_i\). 
\end{proof}

\sectiondivider

\paragraph{Boundedness:} Even when $f$ is bounded, boundedness only restricts the range of $f$, but does not impose any stability under perturbations to $\bB^*$. Hence, the optimal value may depend critically on a set of size at most $k$, and removing or corrupting those elements can reduce the function value to arbitrarily small levels - and an arbitrary assignment of $p_i$ to $b_i$ permits this. Therefore, the optimal set does not preserve any approximation guarantees in the general case. Since the entire class of bounded submodular functions is itself NP-hard \cite{Feige:2007_nonmonotone_submod, Vondrak:2010_submodular}, therefore, an uninformative function is which encloses this set of bounded submodular functions is itself NP-hard.

\begin{lemma}\label{lemma:helper1}
    Let $S_\mu^*(\E)$ and $S_{f}^*(\E)$ defined above. Then,
    \begin{align}\label{eq:condi}
        \sum_{i\in S_{f}^*(\E)}c_i\geq \sum_{i\in S_\mu^*(\E)}c_i
    \end{align}
\end{lemma}
\begin{proof}
    Based on the definitions of the optimal sets, we have
    \begin{align*}
        f(S_{f}^*(\E))-\sum_{i\in S_{f}^*(\E)}c_i\leq f(S_\mu^*(\E))-\sum_{i\in S_\mu^*(\E)}c_i,
    \end{align*}
    which implies
        \begin{align*}
        0\leq f(S_{f}^*(\E))-f(S_\mu^*(\E))\leq \sum_{i\in S_{f}^*(\E)}c_i-\sum_{i\in S_\mu^*(\E)}c_i.
    \end{align*}
\end{proof}


\begin{lemma} \label{lemma:helper2}
    Suppose that the experts $\E=\setB$ are sorted according to their costs, i.e., $c_1\leq...\leq c_N$. Let 
    $
    \mathcal{R}\deF\{j| p_j\geq p_N\}.
    $
    If 
    $$\sum_{i\in S_{f}^*(\E)}c_i\leq \sum_{j\in \mathcal{R}}c_j,
    $$
    then $N\not\in S_\mu^*(\E)$.
\end{lemma}
\begin{proof}
Proof is by contradiction. Suppose that $N \in S_\mu^*(\mathcal{E})$. Below, we show that this results in $\mathcal{R} \subseteq S_\mu^*(\mathcal{E})$. Then, by applying Lemma~\ref{lemma:helper1}, we obtain a contradiction. 

To show that $\mathcal{R} \subseteq S_\mu^*(\mathcal{E})$, we again use contradiction. Suppose there exists an $i \in \mathcal{R} \setminus S_\mu^*(\mathcal{E})$. By the swap-monotonicity of $f$, and defining $S_{N,i}$ as the set obtained by swapping $N$ with $i$ in $S_\mu^*(\mathcal{E})$, we get $f(S_\mu^*(\E))-f(S_{N,i})\leq0$ and consequently, 
    \begin{align*}
        &\mu(S_\mu^*(\E))-\mu(S_{N,i})=f(S_\mu^*(\E))-f(S_{N,i})-(c_N-c_i)\leq 0.
    \end{align*}
    This yields a contradiction to the optimality of $S_\mu^*(\mathcal{E})$. Therefore, $\mathcal{R} \setminus S_\mu^*(\mathcal{E}) = \emptyset$.
\end{proof}

 \begin{lemma}\label{lemma:helper3}
    Suppose that the experts $\E=\setB$ are sorted according to $p_i-c_i$, i.e., $p_1-c_1\geq...\geq p_N- c_N$. Assume that $f$ is 1-Lipschitz, i.e.,
    \begin{align*}
        0\leq\max_{S\subseteq\E}\frac{f(S\cup\{j\})-f(S\cup\{i\})}{p_j-p_i}\leq1.
    \end{align*}
    (Note: we can easily generalize it to $L$ instead of 1.)
    Let 
    $
    \mathcal{R}\deF\{j| c_N\geq c_j\}.
    $
    If 
    $$\sum_{i\in S_{f}^*(\E)}c_i\leq \sum_{j\in \mathcal{R}}c_j,
    $$
    then $N\not\in S_\mu^*(\E)$.
\end{lemma}
\begin{proof}
    We have
    \begin{align*}
        &\mu(S\cup\{N\})-\mu(S\cup\{j\})=(c_N-c_j)\Big(\frac{f(S\cup\{N\})-f(S\cup\{j\})}{p_N-p_j}\frac{p_N-p_j}{c_N-c_j}-1\Big)
    \end{align*}
    If $N\in S_\mu^*(\E)$ and $j\not\in S_\mu^*(\E)$, then let $S=S_\mu^*(\E)\setminus\{N\}$. Using the above expression, we reach at contradiction, thus $j$ must be in $S_\mu^*(\E)$. The rest follows from Lemma \ref{lemma:helper1}. Note that $\frac{p_N-p_j}{c_N-c_j}\leq1$.
\end{proof}

\textbf{Remark.}
    Consider a special setting in which all experts have the same competencies, $p_1=...=p_N=p$ with potentially different costs. Then, in general, the problem does not reduce to min cost problem. For instance, we could have
    \begin{align*}
        f(\{p,p,p\})-c_1-c_2-c_3\geq f(\{p\})-c_1
    \end{align*}
    Let $f$ be the majority-voting function, then the above inequality becomes
    \begin{align*}
        3p^2(1-p)+p^3-c_1-c_2-c_3\geq p-c_1 \Leftrightarrow 3p^2(1-p)+p^3-c_2-c_3\geq p.  
    \end{align*}
    The above inequity holds, e.g., for  $p=0.7$ and $c_2=.01$ and $c_3=.02$.
    
However, in this special setting, the hardness reduces to P, as one can simply sort the agents according to their costs and selects the top-K (top K with minimum costs). Since we do not know K, it needs to check at most $N$ different subset and selects the best.

\subsection{Uniform Competencies} \label{sec:argf_uniform_compentency}

\begin{theorem}
Suppose \(f\in \mathrm{ARGF}\), and suppose the competency vector \(\pB\) takes only
\(K\) distinct values, where \(K\) is a fixed constant. Then the \uMax problem
\[
    \max_{S\subseteq \setB}
    \left[
        f(S)-\sum_{i\in S}c_i
    \right]
\]
can be solved exactly in time \(O(N^K)\), up to the cost of oracle evaluations of \(f\).
\end{theorem}

The procedure is stated explicitly in Algorithm~\ref{alg:competency-classes}. It
first sorts each competency class by cost, then enumerates all
\(\prod_{\ell=1}^K(n_\ell+1)\le(N+1)^K\) class-count vectors; for each count vector
it forms the cheapest feasible set by taking the corresponding cost-prefix from each
class, evaluates the objective once, and keeps the best set seen.

\begin{algorithm}[h]
\caption{Exact ARGF maximization with \(K\) competency classes}
\label{alg:competency-classes}
\begin{algorithmic}[1]
\Require Ground set \(N\); competency classes \(C_1,\dots,C_K\); costs \((c_i)_{i\in N}\); value oracle \(f\).
\Ensure A set \(\bOPT\) maximizing \(\mu(S)=f(S)-\sum_{i\in S}c_i\).
\For{\(\ell=1\) to \(K\)}
    \State Sort \(C_\ell\) by non-decreasing cost as \(i_{\ell,1},\dots,i_{\ell,n_\ell}\), so that \(c_{i_{\ell,1}}\le\cdots\le c_{i_{\ell,n_\ell}}\).
\EndFor
\State \(\bOPT\gets\emptyset\);\quad \(\mu^\star\gets-\infty\)
\ForAll{count vectors \(x=(x_1,\dots,x_K)\) with \(0\le x_\ell\le n_\ell\) for all \(\ell\)}
    \State \(S(x)\gets\bigcup_{\ell=1}^{K}\{i_{\ell,1},\dots,i_{\ell,x_\ell}\}\) \Comment{cheapest set with these class counts}
    \State \(\mu(S(x))\gets f(S(x))-\sum_{i\in S(x)}c_i\) \Comment{one oracle call to \(f\)}
    \If{\(\mu(S(x))>\mu^\star\)}
        \State \(\mu^\star\gets\mu(S(x))\);\quad \(\bOPT\gets S(x)\)
    \EndIf
\EndFor
\State \Return \(\bOPT\)
\end{algorithmic}
\end{algorithm}

\begin{proof}
We show that Algorithm~\ref{alg:competency-classes} returns an optimal set within the
stated time bound.
Let the distinct competency classes be
\[
    C_1,\dots,C_K,
\]
where all agents in the same class have the same competency value. Write
\[
    n_\ell = |C_\ell|
\]
for each \(\ell\in\{1,\dots,K\}\).

First, observe that \(f\) is symmetric within each competency class. Indeed, let
\(i,j\in C_\ell\). Then
\[
    p_i=p_j.
\]
By the Competency Property, for every \(B\subseteq N\setminus\{i,j\}\),
\[
    p_i\ge p_j
    \implies
    f(B\cup\{i\})\ge f(B\cup\{j\}),
\]
and also
\[
    p_j\ge p_i
    \implies
    f(B\cup\{j\})\ge f(B\cup\{i\}).
\]
Therefore,
\[
    f(B\cup\{i\})=f(B\cup\{j\}).
\]
Thus, exchanging two agents with the same competency never changes the value of \(f\).

It follows that \(f(S)\) depends only on the number of selected agents from each
competency class. That is, if two sets \(S,T\subseteq N\) satisfy
\[
    |S\cap C_\ell|=|T\cap C_\ell|
    \qquad
    \text{for all }\ell=1,\dots,K,
\]
then
\[
    f(S)=f(T).
\]

Now consider a count vector
\[
    x=(x_1,\dots,x_K),
\]
where
\[
    0\le x_\ell\le n_\ell
    \qquad
    \text{for all }\ell.
\]
The value \(f(S)\) is the same for every set \(S\) satisfying
\[
    |S\cap C_\ell|=x_\ell
    \qquad
    \text{for all }\ell.
\]
Therefore, for this fixed count vector, maximizing
\[
    f(S)-\sum_{i\in S}c_i
\]
is equivalent to minimizing the cost term
\[
    \sum_{i\in S}c_i
\]
among all sets with the prescribed counts.

Hence, for each class \(C_\ell\), we sort the agents by increasing cost:
\[
    c_{i_{\ell,1}}\le c_{i_{\ell,2}}\le \cdots \le c_{i_{\ell,n_\ell}}.
\]
For a fixed count \(x_\ell\), the optimal choice from class \(C_\ell\) is the prefix
\[
    \{i_{\ell,1},\dots,i_{\ell,x_\ell}\}.
\]

Thus, for each count vector \(x=(x_1,\dots,x_K)\), define
\[
    S(x)
    =
    \bigcup_{\ell=1}^K
    \{i_{\ell,1},\dots,i_{\ell,x_\ell}\}.
\]
Then \(S(x)\) is the cheapest set among all sets with exactly \(x_\ell\) selected agents
from each class \(C_\ell\).

It remains only to enumerate all possible count vectors \(x\). The number of such
vectors is
\[
    \prod_{\ell=1}^K (n_\ell+1)
    \le
    (N+1)^K.
\]
For each count vector \(x\), compute
\[
    \mu(S(x))
    =
    f(S(x))-\sum_{i\in S(x)}c_i.
\]
Return the best set \(S(x)\).

Since \(K\) is a fixed constant, \((N+1)^K\) is polynomial in \(N\). Therefore the
problem can be solved exactly in polynomial time.
\end{proof}

\subsection{Approximately-Equal Competencies} \label{sec:argf_approx_equal_compentency}


We now relax the exact-equality assumption of the previous section. Suppose the
competency vector \(p\) takes up to \(N\) distinct values, but the agents can be
partitioned into \(K\) \emph{competency clusters}
\[
    N = C_1 \cup \cdots \cup C_K
    \qquad
    (\text{disjoint}),
\]
whose competencies are numerically close within each part: there are gaps
\(\varepsilon_1,\dots,\varepsilon_K\ge 0\) with
\[
    |p_i - p_j| \le \varepsilon_a
    \qquad
    \text{for all } a\in\{1,\dots,K\} \text{ and all } i,j\in C_a.
\]
Write \(n_a=|C_a|\). Setting all \(\varepsilon_a=0\) recovers the exact \(K\)-class
setting of the previous section.

\paragraph{The ordinal obstruction.}
The Competency Property is purely \emph{ordinal}: it constrains the order of the
marginal values \(f(B\cup\{i\})\) but never their magnitude. Consequently, bounding the
gaps \(\varepsilon_a\) alone yields no improvement. Indeed, the hardness reduction for
ARGF Maximization places all \(N\) competencies \(b_i=(n-i+1)/(2n^2)\) inside a single
cluster of diameter \(b_1-b_n=(n-1)/(2n^2)=O(1/n)\), yet the resulting instance is
\(n^{1-\delta}\)-inapproximable; moreover that instance is \(O(1)\)-Lipschitz in \(p\),
so a Lipschitz hypothesis by itself does not break hardness either. To exploit the gaps
we must \emph{quantitatively} tie value differences to competency differences.

\begin{assumption}[Lipschitz competency]\label{ass:lipschitz}
There is a constant \(L\ge 0\) such that for all distinct \(i,j\in N\) and all
\(B\subseteq N\setminus\{i,j\}\),
\[
    \bigl| f(B\cup\{i\}) - f(B\cup\{j\}) \bigr|
    \le
    L\,|p_i - p_j|.
\]
\end{assumption}

Under this assumption we treat the clusters as competency classes  and run the
count-vector enumeration of the previous section, see
Algorithm~\ref{alg:competency-classes}.

\begin{lemma}[Within-cluster value stability]\label{lem:stability}
Suppose Assumption~\ref{ass:lipschitz} and the gap bound hold. Let
\(S,S'\subseteq N\) have the same cluster profile, i.e.\ \(|S\cap C_a|=|S'\cap C_a|\)
for every \(a\in\{1,\dots,K\}\). Then
\[
    \bigl| f(S) - f(S') \bigr|
    \le
    L\sum_{a=1}^K |S\cap C_a|\,\varepsilon_a.
\]
\end{lemma}

\begin{proof}
Because the cluster profiles of \(S\) and \(S'\) agree, for each cluster \(a\) we have
\[
    |(S\setminus S')\cap C_a| = |(S'\setminus S)\cap C_a|.
\]
Hence \(S\) can be transformed into \(S'\) by a sequence of single-element swaps, each
removing some \(i\in(S\setminus S')\cap C_a\) and inserting some
\(j\in(S'\setminus S)\cap C_a\) from the \emph{same} cluster. Consider one such swap
applied to the current set, and let \(B\) be that set with \(i\) removed, so that
\(i,j\notin B\). The value changes by
\[
    f(B\cup\{j\}) - f(B\cup\{i\}),
\]
whose magnitude is at most \(L\,|p_i-p_j|\le L\varepsilon_a\) by
Assumption~\ref{ass:lipschitz} and the gap bound. The number of swaps performed in
cluster \(a\) is \(|(S\setminus S')\cap C_a|\le|S\cap C_a|\). Summing the per-swap
bounds over all swaps and applying the triangle inequality,
\[
    \bigl| f(S)-f(S') \bigr|
    \le
    \sum_{a=1}^K |(S\setminus S')\cap C_a|\,L\varepsilon_a
    \le
    L\sum_{a=1}^K |S\cap C_a|\,\varepsilon_a. \qedhere
\]
\end{proof}

\begin{theorem}\label{thm:cluster-approx}
Suppose \(f\in\mathrm{ARGF}\) satisfies Assumption~\ref{ass:lipschitz}, and that the
competency clusters \(C_1,\dots,C_K\) with gaps \(\varepsilon_1,\dots,\varepsilon_K\)
are given. Let \(\bOPT\) be an optimal solution and write
\(x_a^\star=|\bOPT\cap C_a|\). Then Algorithm~\ref{alg:competency-classes} runs in time
\(O(N^K)\), up to oracle evaluations of \(f\), and returns a set \(S_{\mathrm{alg}}\)
with
\[
    \mu(S_{\mathrm{alg}})
    \ge
    \mu(\bOPT) - L\sum_{a=1}^K x_a^\star\,\varepsilon_a
    \ge
    \mu(\bOPT) - L\sum_{a=1}^K n_a\,\varepsilon_a.
\]
In particular, if \(\varepsilon_a=0\) for all \(a\), the algorithm is exact.
\end{theorem}

\begin{proof}
Let \(x^\star=(x_1^\star,\dots,x_K^\star)\) be the cluster profile of \(\bOPT\).
Algorithm~\ref{alg:competency-classes} enumerates every cluster-count vector, so in
particular it constructs \(S(x^\star)\), the cheapest set whose cluster profile is
\(x^\star\). Since within each cluster the algorithm selects a minimum-cost prefix,
\[
    \sum_{i\in S(x^\star)} c_i \le \sum_{i\in \bOPT} c_i.
\]
Both \(S(x^\star)\) and \(\bOPT\) have cluster profile \(x^\star\), so
Lemma~\ref{lem:stability} yields
\[
    f(S(x^\star)) \ge f(\bOPT) - L\sum_{a=1}^K x_a^\star\,\varepsilon_a.
\]
Combining the two displays,
\[
    \mu(S(x^\star))
    = f(S(x^\star)) - \sum_{i\in S(x^\star)}c_i
    \ge \mu(\bOPT) - L\sum_{a=1}^K x_a^\star\,\varepsilon_a.
\]
The algorithm returns the best set it evaluates, so
\(\mu(S_{\mathrm{alg}})\ge\mu(S(x^\star))\); this proves the first inequality, and the
second follows from \(x_a^\star\le n_a\). The running time is dominated by enumerating
\(\prod_{a=1}^K(n_a+1)\le(N+1)^K\) count vectors, each requiring one oracle call and
\(O(N)\) work, for a total of \(O(N^K)\) up to oracle evaluations.
\end{proof}

In the following, we consider a special function class of ARGF that allows for the quantification of the ordinal competency ranking, which implicitly induces a monotone structure. Under this consideration and an additional bound on the costs, we can obtain stronger approximation guarantees by reducing the problem to the Maximum Independent Set.

\newpage

\clearpage

\input{sections/learning_appendix}

\section{Supplemental Information and Theoretical Models}

\subsection{Crowdsourcing Scheme with Equilibrium} \label{sec:equilibrium_structure}

To better reflect environments where the principal incentivizes agents to participate in a collective task, where each agent's actions are verifiable - a more appropriate incentive mechanism for online crowdsourcing platforms - is one where the agents actions are visible, and agents are only compensated when the agent puts in a verifiable effort. This setting stipulates that the participation of the agent(s) are visible to the principal, and that the remuneration to the agents are compensated once their participation is confirmed. Let $\beta_b$ denote the percentage of value oracle outcome agreed to be paid from the principal to agent $b$ upon completion of the task. This leads to the following principle's net utility function,
\begin{align}
    \utlA(\bB) &= \Big(1 - \sum_{b \in \bB} \beta_b \Big) f(\bB) .
\end{align}
On the other hand, followers decide to participate when the payment they receive exceeds their costs. Thus, at the Stackelberg equilibrium, the following inequalities must hold,
\begin{align}
    \beta_b f(\bB)  \geq c_i, \qquad \forall b \in \bB. \label{eq:in_grp_eq_cond_visible} \\
    c_i > \beta_b f(\bB \cup \{b\} ), \qquad \forall b \notin \bB. \label{eq:out_grp_eq_cond_visible}
\end{align}
Equation \eqref{eq:in_grp_eq_cond_visible} states that, at equilibrium, participants receive an agreed payment that exceeds their costs. To express the utility of the agents,

\begin{align}
    \utlB_i(\aB, \bB) = \beta_b f(\bB) - c_i. 
\end{align}

In contrast, equation \eqref{eq:out_grp_eq_cond_visible} shows that for non-participants, the cost of joining would exceed the payment they would receive if they were part of the group. 
To find the optimal subset $\bOPT$, we revisit the principal's (leader) net utility function,

\begin{align}
    \utlA(\bB) &= \left(1 - \sum_{b \in \bB} \frac{c_i}{f(\bB) }  \right) f(\bB) = f(\bB) - \sum_{b \in \bB} c_i. \label{eq:principal_reward_eq_visible}
\end{align}


It is trivial to derive (although not immediately intuitive) that the solution to the optimal solution posed in Eq. \eqref{eq:principal_reward_eq_visible} can be solved greedily if $f(\bB)$ is additive. In general if $f$ is additive w.r.t. $\bB$ an FPTAS solution is available by using approximation algorithms \cite{dutting:2023_multi_agent_contract}. The problem reduces to the fixed cost net utility function defined in Eq. \eqref{eq:netUtilFunc}. If the agent's marginal contribution is negative, that is $f(\bB)- f(\bB \, /\ \{b\}) < 0$, as $c_i\geq0$, it is not possible to incentivize the agent under rational agent setting. Therefore, if we are to add  suboptimal agents into the subset, then there exists no rational possibility that will incentivize the suboptimal agent in $f$ to participate at all.

\paragraph{Equilibrium Structure via $\beta$ Incentivization:} We see from Eq. \eqref{eq:principal_reward_eq_visible}, that the percentage of the outcome $f(\bB)$ that equals the fixed cost of each agent $c_i$. Therefore, under perfect information, the optimal strategy would be to solve for $\bOPT$ via Eq. \eqref{eq:principal_reward_eq_visible}, and select $\beta_b$ accordingly for each agent $b$ according to the equilibrium,
\begin{align}
    \beta_b = \frac{c_i}{ f(\bOPT)}, \quad \forall b \in \bOPT, \quad \text{and} \quad
    \beta_b = 0, \quad \forall b \notin \bOPT.
\end{align}

\subsection{Computing the Utility Oracle: \uMax with Modular and Submodular Value Oracles}

The complexity of the computation of the utility oracle largely depends on the complexity of the value oracle $f$. We break down multiple different value oracles which can be used for this study.

\paragraph{$\utlA$ with Additive Value Oracle:} An additive set function $f: 2^{\setB} \to \mathbb{R}$ assigns to each subset $\bB \subseteq \powSetB$ a value defined by the sum of the net rewards of its elements, $f(\bB) = \sum_{b \in \bB} w_b $, where $w_b$ is an additive component of participation of agent $b$, (i.e. associate it as a reward $w_b$ from the principal's perspective). The net utility function is therefore $\utlA(\bB) = \sum_{b \in \bB} w_b - \sum_{b \in \bB} c_i$. This function is modular, meaning it is both additive and linear, satisfying the identity $f(A \cup B) = f(A) + f(B) - f(A \cap B)$ for any $A, B \subseteq \powSetB$. Consequently, the marginal gain of adding any agent $b$ is independent of the current set $\bB$, given by $\utlA(\bB \cup \{b\}) - \utlA(\bB) = w_b - c_i$, which contrasts with submodular functions where marginal gains diminish. The optimal solution to this is trivial, as the optimal solution involves adding elements where $w_b - c_i$ is greatest to least - and if no limitations exist we add all elements to $\bB^*_{\mu}$, where $w_b - c_i > 0$.

\begin{lemma} \label{lem:PolyTAlphaBeta}
    \TXTPolyTCrowdSource{}
\end{lemma}

\begin{proof}
    From Eq. \eqref{eq:principal_reward_eq_visible}, we can see that $\netUtilFunc(\cdot)$ is reduced to a net utility function with additive costs. In this case, so long as $w_b - c_i > 0$, we can include $b$ into the subset, as there are no constraints on the total cost.

    
    
    

    
\end{proof}

\textbf{Remark.} Certain configuration of knapsack constraints can also make this solveable in polynomial time. For example if there exists an additional constraint that limits the number of agents selectable (i.e. $|\bB| < K$) then we simply select the top $K$ agents ranked by their marginal contributions $w_b - c_i$. However, if there is a bound on the total participants cost, i.e., $\sum_{b\in\mathbf{b}}c_i< C$, then this becomes a general NP-complete knapsack problem with poly-time approximations available.

\paragraph{$\utlA$ with Submodular Value Oracle:} Consider $f: 2^{\setB} \to \mathbb{R}$ is a \emph{monotone submodular} function and $c: N \to \mathbb{R}_{+}$ assigns strictly positive costs to elements. This presents a common optimization problem in combinatorial and submodular optimization is to maximize a set function penalized by additive costs. When $f$ is submodular, the resulting objective remains submodular (see below) but typically becomes \textit{non-monotone}, even if \( f \) itself is monotone, and \(c: N \to \mathbb{R}_+\) assigns a cost to each element. 
Such problems arise naturally in economics, influence maximization, and sensor placement, where one seeks to balance utility against cost. Lagrangian relaxations of constrained problems, where the cost is weighted by a parameter, are widely used as heuristics but do not admit formal optimality guarantees in the discrete setting \cite{larsson2024, guignard1980}. 
\begin{lemma} \label{lem:submodularToUCS}
    \textbf{Submodularity Preservation:} If $f$ is submodular, then $\netUtilFunc(\bB) = f(\bB) - \sum_{b \in \bB} c(\bB)$ remains submodular.
\end{lemma}

\begin{proof}

Let $\aB \subseteq \powSetB$ and $\mathbf{b} \subseteq \powSetB$ represent subsets. Further, let $m(\mathbf{b}) = -\sum_{b \in \mathbf{b}} c_i$ be the cost function. Since $c_i$ are element-wise constants, $m(\mathbf{b})$ is \emph{modular}:
    \begin{align}
    m(\mathbf{a} \cup b) - m(\mathbf{a}) = m(b) = m(\mathbf{b} \cup b) - m(\mathbf{b}), \quad \forall \mathbf{a} \subseteq \mathbf{b} \subseteq V, x \notin \mathbf{b}.
    \end{align}
    Now, for any $\mathbf{a} \subseteq \mathbf{b} \subseteq V$ and $x \notin \mathbf{b}$:
    \begin{align}
    \netUtilFunc(\mathbf{a} \cup b) - \netUtilFunc(\mathbf{a}) &= [f(\mathbf{a} \cup b) + m(\mathbf{a} \cup b)] - [f(\mathbf{a}) + m(\mathbf{a})] \\
    &= [f(\mathbf{a} \cup b) - f(\mathbf{a})] + [m(\mathbf{a} \cup b) - m(\mathbf{a})].
    \end{align}
    Similarly:
    \begin{align}
    \netUtilFunc(\mathbf{b} \cup b) - \netUtilFunc(\mathbf{b}) = [f(\mathbf{b} \cup b) - f(\mathbf{b})] + [m(\mathbf{b} \cup b) - m(\mathbf{b})]
    \end{align}
    By submodularity of $f$, i.e., $f(\mathbf{a} \cup b) - f(\mathbf{a}) \geq f(\mathbf{b} \cup b) - f(\mathbf{b})$  and by modularity of $m$, 
    we obtain
    \begin{align}
    \netUtilFunc(\mathbf{a} \cup b) - \netUtilFunc(\mathbf{a}) \geq \netUtilFunc(\mathbf{b} \cup b) - \netUtilFunc(\mathbf{b}),
    \end{align}
    which establishes the submodularity of $\mu$. 

\end{proof}

For the unconstrained non-monotone submodular settings, the double greedy algorithm of \cite{buchbinder2015tight} achieves a tight worst-case $1/2$-approximation guarantee, while simple greedy heuristics generally lack guarantees. 
\begin{namedtheorem}[I.1 from  \cite{buchbinder2015tight}] \label{thm:buchbinderSubmodularApprox}
For unconstrained non-monotone submodular maximization:
\begin{enumerate}
    \item The double greedy algorithm achieves a worst-case $\frac{1}{2}$-approximation.
    \item No polynomial-time algorithm can achieve $(\frac{1}{2} + \epsilon)$-approximation for any $\epsilon > 0$, unless P = NP.
\end{enumerate}
\end{namedtheorem}
When the problem includes additional constraints, such as a knapsack or matroid constraint, continuous greedy and related techniques~\cite{sviridenko2004submodular, calinescu2011maximizing} achieve near-optimal \((1-1/e)\)-approximations for monotone submodular objectives. 
However, as discussed above, the function $g(\bB) = f(\bB) - \sum_{b \in \bB} c_i$ is in general \emph{non-monotone submodular}, and for unconstrained maximization of such functions, the optimal approximation guarantee is $\frac{1}{2}$, achievable via the double greedy algorithm. Non-monotone submodular maximization with constraints typically admits weaker guarantees, such as \(1/e\) via non-monotone continuous greedy~\cite{lee2009nonmonotone}. Table \ref{tab:submodular_maximization} summarizes the main formulations and known guarantees for submodular functions.

    


\begin{table}[ht]
\small
\centering
\caption{Canonical Submodular Maximization Settings with Additive Costs}
\label{tab:submodular_maximization}
\begin{tabular}{l l c l}
\toprule
\textbf{$f$ Type} & \textbf{Constraint} & \textbf{Guarantee} & \textbf{Algorithm} \\
\midrule
Non-monotone & None & $1/2$ &
Double Greedy~\cite{buchbinder2015tight} \\

Monotone & Knapsack $c(S)\le B$ & $1-1/e$ &
Greedy + Partial Enumeration~\cite{sviridenko2004submodular} \\

Monotone & Matroid & $1-1/e$ &
Continuous Greedy~\cite{calinescu2011maximizing} \\

Non-monotone & Knapsack / Matroid & $1/e$ &
Non-monotone Continuous Greedy~\cite{lee2009nonmonotone} \\
\bottomrule
\end{tabular}
\end{table}




\clearpage

%% file: sections/learning_appendix.tex
\section{Proofs for Online Learning Section}

\subsection{Proof of Lemma \ref{lem:DemandLearnBound}} \label{prf:DemandLearnBound}

\textit{\TXTDemandLearnBound}

\begin{proof}

After \(T_i\) queries to agent \(i\),
\[
\textup{\texttt{W}}_{i,T_i}
\le 2^{-T_i}.
\]

Initially, the feasible interval is
\[
\bigl[\lcB^{(c)}_{i,0},\ucB^{(c)}_{i,0}\bigr]
=
[\underline c,\bar c]=[0,1].
\]
Therefore,
\[
\textup{\texttt{W}}_{i,0}
=
\ucB^{(c)}_{i,0}-\lcB^{(c)}_{i,0}
=
\bar c-\underline c
=
1.
\]

At each query \(t\), the principal offers agent \(i\) the payment
\(\aB_i^t\), and agent \(i\) participates if and only if
\[
\aB_i^t\ge c_i.
\]
Suppose the principal applies midpoint bisection to the feasible cost
interval
\[
\bigl[\lcB^{(c)}_{i,t},\ucB^{(c)}_{i,t}\bigr].
\]

If the reported cost estimate is the midpoint
\[
\widehat c_{i,T_i}
\deF
\frac{\lcB^{(c)}_{i,T_i}+\ucB^{(c)}_{i,T_i}}{2},
\]
then
\[
\left|\widehat c_{i,T_i}-c_i\right|
\le 2^{-(T_i+1)}.
\]

Also, at query \(t\), the principal offers the midpoint of the current
feasible interval:
\[
\aB_i^t
=
\frac{
\lcB^{(c)}_{i,t-1}+\ucB^{(c)}_{i,t-1}
}{2}.
\]

If agent \(i\) accepts, then \(\aB_i^t\ge c_i\), and hence
\[
c_i\le \aB_i^t.
\]
The bounds are updated as
\[
\lcB^{(c)}_{i,t}
=
\lcB^{(c)}_{i,t-1},
\qquad
\ucB^{(c)}_{i,t}
=
\aB_i^t.
\]

If agent \(i\) rejects, then \(\aB_i^t<c_i\), and hence
\[
c_i>\aB_i^t.
\]
The bounds are updated as
\[
\lcB^{(c)}_{i,t}
=
\aB_i^t,
\qquad
\ucB^{(c)}_{i,t}
=
\ucB^{(c)}_{i,t-1}.
\]

Thus, after every query, the true cost remains in the feasible interval:
\[
c_i
\in
\bigl[\lcB^{(c)}_{i,t},\ucB^{(c)}_{i,t}\bigr].
\]
Moreover, since \(\aB_i^t\) is the midpoint,
\[
\textup{\texttt{W}}_{i,t}
=
\frac12\textup{\texttt{W}}_{i,t-1}.
\]
It follows by induction that
$
\textup{\texttt{W}}_{i,T_i}
=
2^{-T_i}\textup{\texttt{W}}_{i,0}
=
2^{-T_i}
$. Because \(\widehat c_{i,T_i}\) is the midpoint of an interval containing
\(c_i\),
\[
\left|\widehat c_{i,T_i}-c_i\right|
\le
\frac12\textup{\texttt{W}}_{i,T_i}
\le
2^{-(T_i+1)}.
\]

Finally, for every integer \(T_i\ge1\),
\[
2^{-T_i}\le\frac1{T_i}.
\]
Therefore,
\[
\textup{\texttt{W}}_{i,T_i}
\le\frac1{T_i},
\]
and
\[
\left|\widehat c_{i,T_i}-c_i\right|
\le
2^{-(T_i+1)}
\le
\frac1{2T_i}.
\]
\end{proof}

\begin{algorithm}[h!]
\caption{Learning the Net Utility Function with Additive Value Oracles}
\label{alg:learn_with_additive_vo}
\begin{algorithmic}[1]
\Require Agents $i\in\setB$ with costs $c_i>0$; horizon $T$; confidence $\delta\in(0,1)$.

\State Initialize for all $i$: $n_i\gets 0$, $\hat\mu_i\gets 0$, $i_i\gets 0$; set $\mathcal U\gets\setB$.
\For{$t=1,2,\dots,T$} \Comment{Phase I: identification (breakage via UCB)}
    \If{$\mathcal U=\emptyset$} \State \textbf{break} \EndIf
    \State Incentivize all agents with  $\aB_i \gets \hat{c}_i$ via dynamic pricing \cite{kleinberg:2003_demand_learning}.
    \State $\cBound_i(t) \gets \sqrt{\frac{2\log(2NT/\delta)}{n_i}}$; 
    $\bar{\mu}_i(t) \gets \hat\mu_i(t) + \cBound_i(t)$; 
    $\underline{\mu}_i(t) \gets \hat\mu_i(t) - \cBound_i(t)$.
    \If{$\underline{\mu}_i(t)>0$} \Comment$\hat{w}_i - \hat{c}_i > 0$ with probability $1-\delta$.
        \State $\mathcal U \gets \mathcal U \cup\{i_t\}$.
    \EndIf
\EndFor
\State $\tau\gets t$.

\For{$t=\tau+1,\tau+2,\dots,T$} \Comment{Phase II: pricing (retained agents only)}
    \For{$i \in \mathcal{U} $}
        \State Post $\aB_i \gets \hat{c}_i$ via dynamic pricing \cite{kleinberg:2003_demand_learning}.
    \EndFor
\EndFor
\end{algorithmic}
\end{algorithm}

\clearpage

\subsection{Proof of Lemma \ref{lem:red_val_learn_additive}} \label{prf:red_val_learn_additive}

\textit{\TXTReducValLearnAdditiveValueOracle}

\begin{proof}
    Each agent $i \in \setB$ is associated with an unknown expected contribution $w_i \deF \mathbb{E}[f_b]$ and a cost $c_i > 0$. In the unconstrained knapsack setting, the optimal subset consists of all agents satisfying
    \begin{align}
    w_i > c_i .
    \end{align}
    We define the optimal inclusion indicator as,
    \begin{align}
    i^* \deF \mathbb{I}\{\mu_i > c_i\}.
    \end{align}
    
    Since $\mu_i$ is unknown, the learner maintains an empirical mean $\hat{\mu}_b(t)$ and confidence radius $\epsilon_i(t)$ obtained via an upper confidence bound (UCB) scheme. At time $t$, define
    \begin{align}
    \ucB_i(t) \deF \hat{\mu}_b(t) + \epsilon_i(t),
    \qquad
    \lcB_i(t) \deF \hat{\mu}_b(t) - \epsilon_i(t),
    \end{align}
    where $\epsilon_i(t) = \Theta\!\left(\sqrt{\frac{\log T}{n_i(t)}}\right)$ and $n_i(t)$ denotes the number of samples collected from agent $b$ up to time $t$. We say that agent $b$ undergoes \emph{breakage} at the stopping time
    
    \begin{align}
    \tau_i \deF \inf\left\{ t : \lcB_i(t) > c_i \;\; \text{or} \;\; \ucB_i(t) \le c_i \right\}.
    \end{align}
    With probability at least $1-\delta$, breakage yields correct classification, namely
    \begin{align}
    \lcB_i(\tau_i) > c_i \;\Rightarrow\; \mu_i > c_i,
    \qquad
    \ucB_i(\tau_i) \le c_i \;\Rightarrow\; \mu_i \le c_i .
    \end{align}
    
    Accordingly, define the learned inclusion decision
    \begin{align}
    b_i \deF
    \begin{cases}
    1, & \text{if } \lcB_i(\tau_i) > c_i, \\
    0, & \text{if } \ucB_i(\tau_i) \le c_i .
    \end{cases}
    \end{align}
    
    Standard concentration arguments imply that the sample complexity required to reach breakage satisfies
    \begin{align}
    n_i(\tau_i) = \Theta\!\left( \frac{\log T}{(\mu_i - c_i)^2} \right),
    \end{align}
    for all agents such that $\mu_i \neq c_i$. Once breakage has occurred for all agents, the remaining regret arises solely from learning the optimal incentivization prices for agents with $b_i = 1$. For each retained agent, we apply the demand-learning algorithm of \cite{kleinberg:2003_demand_learning}, which guarantees regret
    \begin{align}
    \bigO(\log \log T)
    \end{align}
    per agent in learning the effective cost parameter. Since regret contributions are additive across agents, the total regret incurred by incentivizing the resulting subset satisfies,
    
    \begin{align}
        R_T = \bigO\!\left( N \log \log T \right),
    \end{align}
    assuming all retained agents are optimal.
\end{proof}

\clearpage